\documentclass[fleqn,usenatbib]{mnras}

\usepackage{newtxtext,newtxmath}

\usepackage[T1]{fontenc}

\DeclareRobustCommand{\VAN}[3]{#2}
\let\VANthebibliography\thebibliography
\def\thebibliography{\DeclareRobustCommand{\VAN}[3]{##3}\VANthebibliography}

\usepackage{longtable}
\usepackage{hyperref}
\usepackage{rotating}
\usepackage{booktabs}
\usepackage{siunitx}
\usepackage{longtable}
\usepackage{booktabs}
\usepackage{xcolor}
\usepackage{caption}
\usepackage{graphicx}
\usepackage{dblfloatfix}
\usepackage{booktabs}
\usepackage{float}
\usepackage{placeins}
\usepackage{graphicx}
\usepackage{caption}
\usepackage{subcaption}
\usepackage{threeparttablex}
\usepackage{graphicx}	
\title[XSPECT view of Cygnus X-1]
{XSPECT View of Spectral Variability and State Transition in Cygnus X-1}

\author[J. Anandh and V. Jithesh]{
J. Anandh,$^{1}$\thanks{E-mail: anandhvtkd@gmail.com}
V. Jithesh,$^{1}$\thanks{E-mail: jithesh.v@christuniversity.in}
\\
$^{1}$Centre of Excellence in Astronomy and Astrophysics (CEAA),
Department of Physics and Electronics, Christ University,
Bengaluru 560029, India
}

\date{Accepted XXX. Received YYY; in original form ZZZ}

\pubyear{\the\year{}}

\begin{document}
\label{firstpage}
\pagerange{\pageref{firstpage}--\pageref{lastpage}}
\maketitle

\begin{abstract}

We analysed X-ray spectra of Cygnus X-1 collected with the X-ray Spectroscopy and Timing (XSPECT) payload onboard India’s first X-ray Polarimetry Satellite (XPoSat) from June 2024 to October 2025, comprising 109 observations. The spectral analysis using the model combination of multicolour disc blackbody, thermal Comptonisation, and Gaussian emission line components revealed two spectral states during the XSPECT observations: the hard and intermediate states. The source spends most of its time in the hard state, exhibits X-ray flares, then transitions to the intermediate state but fails to proceed to the soft state. Our study indicates that the observed 'failed' state transition may be due to an insufficient mass accretion rate and dominant Comptonised emission, which prevent a complete transition to the soft state. The source luminosity varied by at least a factor of 9 across these observations, with the Comptonisation component being the primary contributor at lower flux levels, whereas the disc contribution becomes prominent at higher flux levels. We also explored the long-term variability properties of the source using parameter correlations and observed statistically significant correlations among the best-fit spectral parameters. The spectral parameters exhibit distinct and statistically significant correlations in the intermediate state and hard state, indicating different accretion regimes – a corona-dominated hard state and a transitional intermediate state with evolving disc-corona coupling.

\end{abstract}




\section{Introduction} \label{sec:intro}

X-ray binaries (XRBs) are systems in which a compact object gathers matter from a companion star, resulting in intense X-ray emissions. The classification of XRBs is based on the type of compact object: neutron star XRBs (NSXRBs) and black hole XRBs (BHXRBs), and the mass of the companion star: high-mass X-ray binaries (HMXRBs) and low-mass X-ray binaries (LMXRBs) \citep{1997xrb..book.....L,2006ARA&A..44...49R,2010LNP...794...53B}. The soft X-ray component in XRBs is believed to be produced by thermal radiation from an optically thick, geometrically thin accretion disc \citep{1973A&A....24..337S}, generally known as the standard accretion disc, where the effective temperature varies with the radius as $T(r) \propto r^{-3/4}$. The hard X-ray component is believed to originate from inverse Compton scattering of disc photons by hot electrons in an inner hot flow or corona \citep{1980A&A....86..121S,1991ApJ...380L..51H}. In addition, X-ray spectra exhibit characteristic spectral features such as the Fe K$\alpha$ emission line and the Compton reflection hump produced when coronal radiation is reflected by the accretion disc \citep{1991MNRAS.249..352G}. 

BHXRBs exhibit different spectral states, including the low/hard state (LHS), intermediate state, and high/soft state (HSS), depending on the geometry of the accretion flow and emission mechanisms \citep{2006ARA&A..44...49R, 2006csxs.book..157M}. In LHS, the spectrum is dominated by a hard power law component with a photon index $1.5 \lesssim \Gamma \lesssim 2$, generally interpreted as Comptonisation of soft seed photons in a hot corona or inner flow \citep{2007A&ARv..15....1D,2022hxga.book....9K}. A comparatively weak thermal disc component with an inner disc temperature of $< 0.3$ keV can be seen in soft X-rays, which provide seed photons for Comptonisation. In HSS, the X-ray emission is dominated by thermal radiation from the accretion disc, with a disc contribution exceeding $\sim 75\%$ and minimal variability. In the intermediate state, both the thermal accretion disc and the non-thermal Comptonised components contribute to the X-ray spectra, which are further classified into hard and soft intermediate states, with the dominant contribution coming from the hard and soft components, respectively. The spectrum in these states is softer than in the LHS \citep{1997ApJ...489..865E,1998ApJ...505..854E,2006ARA&A..44...49R}.

BHXRBs exhibit state transitions frequently. In transient sources, they will follow a q-shaped evolutionary track during the complete outburst \citep{Fender2004,2005Ap&SS.300..107H,2005A&A...440..207B, 2006ARA&A..44...49R, 2010LNP...794...53B} and evolve through different spectral states (hard -> intermediate -> soft -> intermediate -> hard -> quiescent). However, many transient BHXRBs do not follow the canonical progression, instead, they exhibit a transition from the hard state to the intermediate state and often return to the hard state itself without progression to the soft state. Such a spectral phenomenon is generally called a 'failed' outburst \cite[see][for a detailed study]{2021MNRAS.507.5507A}. Persistent BHXRBs differ fundamentally from the transient ones, which remain active throughout their evolution and do not undergo the large-amplitude outburst cycles and quiescence phases. These sources also exhibit state transitions from the hard to the intermediate and to the soft state. However, in many state transition events, the source may progress to the intermediate state and back to the hard state. Such phenomena are generally accompanied by X-ray flares and are known as 'failed' state transitions \citep{2000A&A...357L..17P, 2003A&A...411L.383P, 2006A&A...447..245W, 2006ApJ...643.1098S}.

In 1964, Cygnus X-1 (hereafter Cyg X-1) was identified as an X-ray source and subsequently verified as a black hole X-ray binary \citep{1965Sci...147..394B, 1972Natur.235...37W, 1972Natur.235..271B} with an O9.7 Iab type supergiant star (HDE 226868) as companion \citep{1973ApJ...179L.123W}. It is a bright, persistent HMXRB in the Milky Way galaxy. \cite{2021Sci...371.1046M} recalculated the binary system parameters of Cyg X-1. The estimated mass of the black hole ($M_{BH}$), the inclination angle ($i$), and the distance to the source ($D$) are $21.2 \pm 2.2 \, M_{\odot}$, $27.51_{-0.57}^{+0.77 \circ}$, and $2.22_{-0.17}^{+0.18}$ kpc, respectively. The mass of the companion star is reported to be $40.6^{+7.0}_{-7.1}\,M_{\odot}$ using Very Long Baseline Array (VLBA) observations \citep{2021Sci...371.1046M}. However, a recent work using the UV and optical spectral analysis reported lower masses for the donor star and the BH \citep {2025A&A...698A..37R}. Different studies suggested a highly spinning black hole for Cyg X-1 using the continuum fitting method \citep{2011ApJ...742...85G, 2014SSRv..183..295M, 2021MNRAS.507.2602K, 2024ApJ...962..101Z} and the relativistic disc reflection studies \citep{2016ApJ...826...87W}.

The variability of Cyg X-1 spans a broad range of timescales, from hours \citep{2013A&A...554A..88G} to years \citep{1994ApJ...434..570T,2003A&A...411L.383P,2006A&A...447..245W,2006ApJ...643.1098S}. In 1999, the source showed an exceptionally bright hard X-ray flaring activity with peak luminosity exceeding $10^{38}$ erg s$^{-1}$ \citep{2001ApJ...555..829S}. This flaring activity lasted for $\sim 1000$ s, and the emission consisted of a highly variable soft component and a weakly varying hard component. Despite the dramatic increase in luminosity, the hardness ratios remained similar to those in the normal hard state. Similar short-timescale flaring activity was reported in Cyg X-1 in both X-ray and radio using RXTE and Ryle telescope observations \citep{2007ApJ...663L..97W}. On 2005 April 16, quasi-simultaneous X-ray and radio flares were observed during the intermediate state of the source. The radio flare lasted for $\sim 15$ minutes, with radio emission increased by a factor of $\sim 3$, and the radio flare lagged behind the X-rays by 413 seconds. In 2023, INTEGRAL detected three extraordinarily bright X-ray flares from Cyg X-1, and these flares lasted for roughly 10 minutes \citep{2025A&A...703A.109T}. However, these short-term flares (in 2023) are neither preceded nor followed by any radio flares. Long-timescale flares were also reported in Cyg X-1 using multi-mission data collected during 1995-2003 \citep{2003ApJ...596.1113G}. Seven major high-flux episodes were recorded during the hard and soft spectral states. These high-flux episodes lasted for $\sim $28,000\,s and the peak flux was 10 times the persistent emission. Despite this notable surge in brightness, the outbursts typically maintained the spectral properties of the prevailing state, indicating that the emission characteristics of the current state persisted rather than transitioning to a different state.

Cyg X-1 exhibited several X-ray flares in 2001, many of which are related to unsuccessful state transitions \citep{2003A&A...407.1039P}. These events were associated with soft spectral characteristics, substantial changes in the power density spectrum, and increased time lags in X-ray emission, suggesting significant changes in the accretion disc-corona flow \citep{2003A&A...407.1039P}. Using the all-sky X-ray monitors, \cite{2013A&A...554A..88G} performed a statistical analysis to understand the stability of the observed spectral state. Their analysis suggested that the hard state is more stable than the soft state and that the source remained in the hard state for more than a week with probability $> 85\%$. A comprehensive study of the state-dependent variability of Cyg X-1 using NuSTAR observations identified 'failed' state transition behaviour in one observation conducted in 2018 \citep{2026ApJ..1003...13D}. In that epoch, the source exhibited a distinct negative correlation between the soft- and hard-band fluxes, lower variability, and a sub-ISCO truncation radius. These properties could not be explained by the standard transitional model, thus suggesting an unstable disc structure due to the disruption of the companion star's stellar wind when the disc is close to the BH \citep{2026ApJ..1003...13D}.  These studies indicated that the observed variability of Cyg X-1 encompasses distinct phenomena operating on different timescales, ranging from short-duration flares to longer-timescale spectral state transitions and 'failed' state transitions.

Recently, Cyg X-1 was monitored by Insight-HXMT and NICER observatories. A broadband (1-150 keV) spectral-timing investigation of the source using Insight-HXMT observations conducted during 2017-2020 confirmed that, as the source softens, the intensity of the reflection component systematically increases. During the state transition, they identified a short-term variability feature and a positive correlation between the central frequencies of the variability components and the soft photon index above 15 keV energy  \citep{2022A&A...666A.172Z}. Additionally, the red-noise-dominated power density spectrum (PDS) is traced up to 90 keV in the soft spectral state. This study highlights the importance of broadband coverage in the spectro-timing studies of BHXRBs. The contemporaneous study using NICER monitoring observations (during 2017 - 2022) of Cyg X-1 explored the spectro-timing behaviour below 1 keV across all states \citep{2024A&A...687A.284K}. In the hard state, the PDS is composed of two broad Lorentzians: the lower-frequency Lorentzian, which dominates at lower energies and is associated with the disc components, while the higher-frequency Lorentzian contributes to the energy above 1.5 keV and is associated with Comptonising plasma. In the soft state, the variability is fundamentally changed, and the PDS is dominated by the strong red noise at higher energies. In addition, the hard and intermediate states showed high coherence between the disc and Comptonisation emissions, while in the soft state, the emissions from these components are not coherent. These studies underscore the significance of integrating long-term monitoring with targeted observations to explore the evolution of spectral states and the geometry of accretion flow in Cyg X-1.

On January 1, 2024, XPoSat, India's first X-ray polarimetric mission, was launched. Together with the X-ray Polarimeter Instrument \citep[POLIX;][]{Paul2016}, the X-ray Spectroscopy and Timing \citep[XSPECT;][]{2025JATIS..11d4007C} payload on board XPoSat offers spectroscopic and timing data in the 0.8--15 keV energy range. XSPECT provides long-term temporal monitoring of X-ray sources using an array of Swept Charge Devices (SCDs). The device has an energy resolution of about 180 eV at 6 keV and an effective area of more than 30 cm$^2$. The 16 SCDs are arranged as 4 quad modules, two of which offer a Field of View (FoV) of $3^{\circ} \times 3^{\circ}$ and the remaining have $2^{\circ} \times 2^{\circ}$ FoV. Of the 16 detectors, 1 detector is covered by a Tantalum sheet of $500\,\mu\mathrm{m}$, to
block soft X-rays and obtain the particle background. Even for bright sources in the 0.8--15 keV energy range, XSPECT can deliver pile-up-free data thanks to its 1 ms readout time.

The main goal of this work is to investigate the spectral evolution of Cyg X-1 using XSPECT observations onboard the XPoSat satellite. Although a more detailed study of the timing properties using XSPECT observations will be presented later, in this paper, we concentrate on the spectral evolution and state transition of the source. This work is structured as follows: the observations used and their reduction are explained in Section 2. The data analysis procedure is described in Section 3. We present the results in Section 4 and discuss them in Section 5. 


\begin{table}
\centering
\caption{XSPECT observation log of Cyg X-1. A, B, C, and D denote X01\_XPC\_T24\_0007, X01\_XPC\_G02\_0004, X01\_XPC\_C24\_0029 and X01\_XPC\_C25\_0006, respectively.}
\label{tab:obs1}
\small
\begin{tabular}{lccc}
\hline\hline
Observation ID & Name & Date & Exposure (s)\\
\hline
A\_20240613	&   XP1 &   2024-06-13  &   76975   \\
A\_20240614	&	XP2	&	2024-06-14	&	83041	\\
A\_20240615	&	XP3	&	2024-06-15	&	83040	\\
A\_20240616	&	XP4	&	2024-06-16	&	82930	\\
A\_20240617	&	XP5	&	2024-06-17	&	81894	\\
A\_20240618	&	XP6	&	2024-06-18	&	77013	\\
A\_20240619	&	XP7	&	2024-06-19	&	40901	\\
A\_20240620	&	XP8	&	2024-06-20	&	41995	\\
A\_20240621	&	XP9	&	2024-06-21	&	42548	\\
A\_20240623	&	XP10	&	2024-06-23	&	83052	\\
A\_20240624	&	XP11	&	2024-06-24	&	83027	\\
A\_20240625	&	XP12	&	2024-06-25	&	82918	\\
A\_20240626	&	XP13	&	2024-06-26	&	81657	\\
A\_20240627	&	XP14	&	2024-06-27	&	82940	\\
A\_20240628	&	XP15	&	2024-06-28	&	83052	\\
A\_20240629	&	XP16	&	2024-06-29	&	82949	\\
A\_20240630	&	XP17	&	2024-06-30	&	82254	\\
A\_20240701	&	XP18	&	2024-07-01	&	82433	\\
A\_20240702	&	XP19	&	2024-07-02	&	83084	\\
A\_20240703	&	XP20	&	2024-07-03	&	82991	\\
A\_20240712	&	XP21	&	2024-07-12	&	78219	\\
A\_20240713	&	XP22	&	2024-07-13	&	78160	\\
A\_20240714	&	XP23	&	2024-07-14	&	82160	\\
A\_20240715	&	XP24	&	2024-07-15	&	83127	\\
A\_20240716	&	XP25	&	2024-07-16	&	78410	\\
A\_20240717	&	XP26	&	2024-07-17	&	82975	\\
A\_20240718	&	XP27	&	2024-07-18	&	81838	\\
B\_20240903	&	XP28	&	2024-09-03	&	82653	\\
B\_20240904	&	XP29	&	2024-09-04	&	82501	\\
B\_20240905	&	XP30	&	2024-09-05	&	82072	\\
B\_20240906	&	XP31	&	2024-09-06	&	82133	\\
B\_20240907	&	XP32	&	2024-09-07	&	82626	\\
B\_20240908	&	XP33	&	2024-09-08	&	82448	\\
B\_20240909	&	XP34	&	2024-09-09	&	82407	\\
B\_20240910	&	XP35	&	2024-09-10	&	76450	\\
B\_20240912	&	XP36	&	2024-09-12	&	82457	\\
B\_20240913	&	XP37	&	2024-09-13	&	82405	\\
B\_20240914	&	XP38	&	2024-09-14	&	82129	\\
B\_20240915	&	XP39	&	2024-09-15	&	81949	\\
B\_20240916	&	XP40	&	2024-09-16	&	82131	\\
B\_20240917	&	XP41	&	2024-09-17	&	82254	\\
B\_20240918	&	XP42	&	2024-09-18	&	66525	\\
B\_20240919	&	XP43	&	2024-09-19	&	81546	\\
B\_20240920	&	XP44	&	2024-09-20	&	82512	\\
B\_20240921	&	XP45	&	2024-09-21	&	82427	\\
B\_20240922	&	XP46	&	2024-09-22	&	82349	\\
B\_20240923	&	XP47	&	2024-09-23	&	82247	\\
B\_20240924	&	XP48	&	2024-09-24	&	76302	\\
B\_20240925	&	XP49	&	2024-09-25	&	82472	\\
B\_20240926	&	XP50	&	2024-09-26	&	82368   \\
B\_20240927	&	XP51	&	2024-09-27	&	82263	\\
B\_20240928	&	XP52	&	2024-09-28	&	81668	\\
B\_20240929	&	XP53	&	2024-09-29	&	82308	\\
B\_20240930	&	XP54	&	2024-09-30	&	82316	\\
C\_20241018	&	XP55	&	2024-10-18	&	71917	\\
C\_20241019	&	XP56	&	2024-10-19	&	71891	\\
C\_20241020	&	XP57	&	2024-10-20	&	71866	\\
C\_20241021	&	XP58	&	2024-10-21	&	71839	\\
C\_20241022	&	XP59	&	2024-10-22	&	71814	\\
C\_20241023	&	XP60    &	2024-10-23	&	71788	\\
C\_20241024	&	XP61	&	2024-10-24	&	71763	\\
C\_20241025	&	XP62	&	2024-10-25	&	71740	\\

\end{tabular}
\end{table}

\begin{table}
\centering

\begin{tabular}{lccc}

C\_20241026	&	XP63	&	2024-10-26	&	12978	\\
C\_20241027	&	XP64	&	2024-10-27	&	71689	\\
C\_20241028	&	XP65	&	2024-10-28	&	71666	\\
C\_20241029	&	XP66	&	2024-10-29	&	59957	\\
C\_20241030	&	XP67	&	2024-10-30	&	48250	\\
C\_20241031	&	XP68	&	2024-10-31	&	48230	\\
C\_20241101	&	XP69	&	2024-11-01	&	59899	\\
C\_20241102	&	XP70	&	2024-11-02	&	48197	\\
C\_20241103	&  	XP71	&	2024-11-03	&	48183   \\
C\_20241104	&	XP72	&	2024-11-04	&	48171   \\
D\_20250819  & XP73 & 2025-08-19 & 82783 \\
D\_20250820  & XP74 & 2025-08-20 & 82675 \\
D\_20250821  & XP75 & 2025-08-21 & 82170 \\
D\_20250829  & XP76 & 2025-08-29 & 82589 \\
D\_20250830  & XP77 & 2025-08-30 & 82493 \\
D\_20250831  & XP78 & 2025-08-31 & 82133 \\
D\_20250901  & XP79  & 2025-09-01  & 103884 \\
D\_20250902  & XP80  & 2025-09-02  & 53434 \\
D\_20250903  & XP81  & 2025-09-03  & 70821 \\
D\_20250904  & XP82  & 2025-09-04  & 70727 \\
D\_20250907  & XP83  & 2025-09-07  & 49112 \\
D\_20250908  & XP84  & 2025-09-08  & 51332 \\
D\_20250918  & XP85  & 2025-09-18  & 72090 \\
D\_20250919  & XP86  & 2025-09-19  & 76232 \\
D\_20250920  & XP87  & 2025-09-20  & 76100 \\
D\_20250921  & XP88  & 2025-09-21  & 58761 \\
D\_20250922  & XP89  & 2025-09-22  & 82429 \\
D\_20250923  & XP90  & 2025-09-23  & 82323 \\
D\_20251004  & XP91  & 2025-10-04  & 72048 \\
D\_20251005  & XP92 & 2025-10-05  & 83383 \\
D\_20251006  & XP93  & 2025-10-06  & 71722 \\
D\_20251007  & XP94  & 2025-10-07  & 82084 \\
D\_20251008  & XP95  & 2025-10-08  & 81980 \\
D\_20251010  & XP96  & 2025-10-10  & 71897 \\
D\_20251011  & XP97  & 2025-10-11  & 71901 \\
D\_20251012  & XP98  & 2025-10-12  & 76139 \\
D\_20251013  & XP99  & 2025-10-13  & 87951 \\
D\_20251014  & XP100  & 2025-10-14  & 71449 \\
D\_20251015  & XP101  & 2025-10-15  & 71826 \\
D\_20251016  & XP102  & 2025-10-16  & 60131 \\
D\_20251017  & XP103  & 2025-10-17  & 71783 \\
D\_20251018  & XP104  & 2025-10-18  & 71762 \\
D\_20251019  & XP105  & 2025-10-19  & 71742 \\
D\_20251020  & XP106  & 2025-10-20  & 71724 \\
D\_20251021  & XP107  & 2025-10-21  & 36689 \\
D\_20251022  & XP108  & 2025-10-22  & 48349 \\
D\_20251023  & XP109  & 2025-10-23  & 48336 \\

\hline
\end{tabular}
\end{table}


\section{OBSERVATIONS AND DATA REDUCTION} \label{sec:style}

We obtained 109 XSPECT observations (Level-1 data) of Cyg X-1 during the period June 2024 to October 2025, which were downloaded from the Indian Space Science Data Center (ISSDC) Data Archive\footnote{\url{https://www.issdc.gov.in/}}, and details of the observations are given in Table \ref{tab:obs1}. The XSPECT pipeline \texttt{xspect\_pipeline\_l1l2} (version 2.3.0), available from the ISSDC website, was used to reduce the data. Using the standard screening criteria, we processed the Level 1 (L1) data with the \texttt{xspl2screen} task available in the XSPECT pipeline, and Level 2 (L2) event files with Good Time Intervals (GTIs) were generated. The \texttt{xspl2specgen} and \texttt{xspl2lcgen} tools were used to generate spectral products and light curves, respectively, for both the $2^{\circ} \times 2^{\circ}$ and $3^{\circ} \times 3^{\circ}$ FoV detectors.


\begin{figure*}
    \includegraphics[width=1.9\columnwidth]{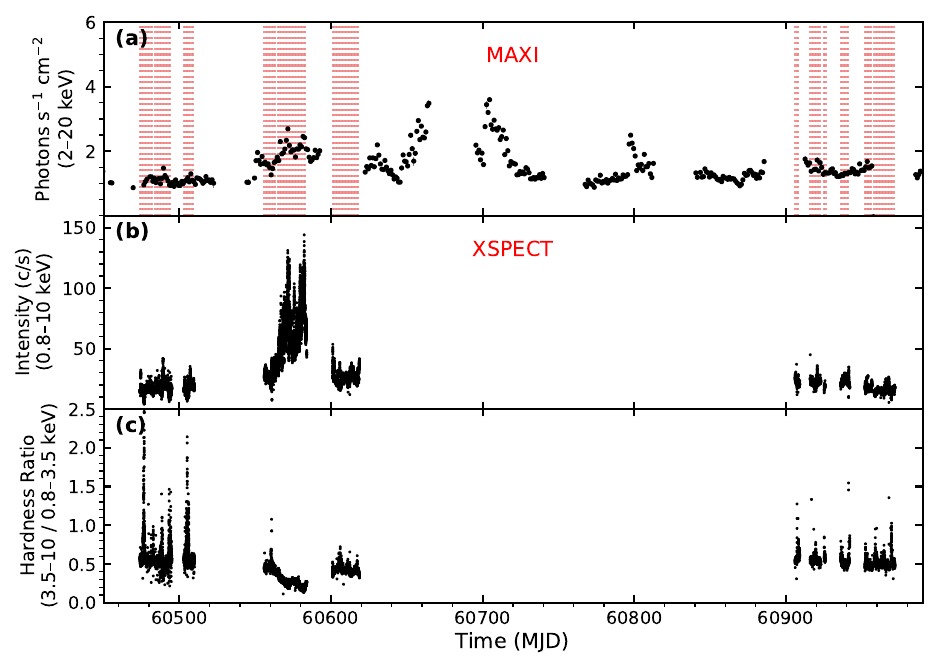}
    \caption{The light curve of Cyg X-1 during the period 2024-2025. Panel (a) shows the daily-averaged 2–20 keV intensity from MAXI, while panel (b) presents the 0.8–10 keV intensity measured with XSPECT onboard XPoSat, using a bin size of 100 s. Panel (c) shows the HR calculated from the 3.5–10 keV (hard) and 0.8–3.5 keV (soft) energy bands. The red shaded regions in the MAXI light curve indicate the epochs covered by the XSPECT observations.
}
    \label{fig:lc_soft}
\end{figure*}

\section{DATA ANALYSIS} \label{sec:floats}
\subsection{Light curve and Hardness Intensity Diagram} \label{subsec:hr} 

Figure~\ref{fig:lc_soft} displays the light curve of Cyg X-1 using the MAXI and XSPECT data during the period 2024-2025. The daily-averaged 2--20~keV MAXI light curve is displayed in the top panel, and the XSPECT light curve in the 0.8--10 keV energy range is shown in the middle panel. The $2^{\circ} \times 2^{\circ}$ and $3^{\circ} \times 3^{\circ}$ FoV detectors of XSPECT were added to plot the light curve with a time bin size of 100\,s. The combined light curve was split into two energy bands: the hard band (3.5--10~keV) and the soft band (0.8--3.5~keV), used to estimate the hardness ratio (HR), which also helps us understand the state evolution and spectral variability of the source. During the initial period of observations, the average intensity (in the 0.8--10 keV band) of the source is $\sim 15$--$20~\rm{counts~s^{-1}}$ with an average HR value of $\sim 0.5$. Later, the source intensity rises sharply, with a maximum count rate of $\sim 140~\rm{counts~s^{-1}}$ and HR drops to $\sim 0.2$.  A similar elevated intensity is observed in the MAXI light curve at the same epochs (see the top panel of Figure~\ref{fig:lc_soft}). This indicates a possible state transition during XSPECT observations. As seen in the middle panel of Figure~\ref{fig:lc_soft}, near the end of the state transition period, XSPECT has no observation on the source for 18 days; however, the intensity in the 2-20 keV MAXI light curve has not changed significantly during that period. The observed state transition could possibly be from the hard state to an intermediate or soft state of BHXRBs ~\citep{2006ARA&A..44...49R}. After the state transition event in September 2024, the source exhibited multiple epochs of elevated intensity in the MAXI light curve, which could be attributable to the state transition. Unfortunately, the XSPECT did not observe the source during that period (between November 2024 and August 2025). In addition, HR increases to $\sim 1.5$ and $\sim 2.5$ in some of the initial observations conducted in June - July 2024, which are seen in the lower panel of Figure \ref{fig:lc_soft}.

\subsection{Spectral Analysis}
 XSPEC v12 \citep{Arnaud1996} was used for the spectral fitting. The spectra were retrieved separately for the $2^{\circ} \times 2^{\circ}$ and $3^{\circ} \times 3^{\circ}$ FoV detectors. Due to the high count rate, we excluded detectors 4--7 from the $3^{\circ} \times 3^{\circ}$ FoV. The spectra of all observations were grouped using the optimal binning method proposed by \cite{2016A&A...587A.151K} through the \texttt{ftgrouppha} task in HEASoft, ensuring a minimum signal-to-noise ratio (S/N) of 3 for each bin. The most recent background and response files (v20250319) from the ISSDC were utilised for the spectral analysis. 

\begin{figure}[h]
\centering
\rotatebox{-90}{
    \includegraphics[width=0.75\linewidth]{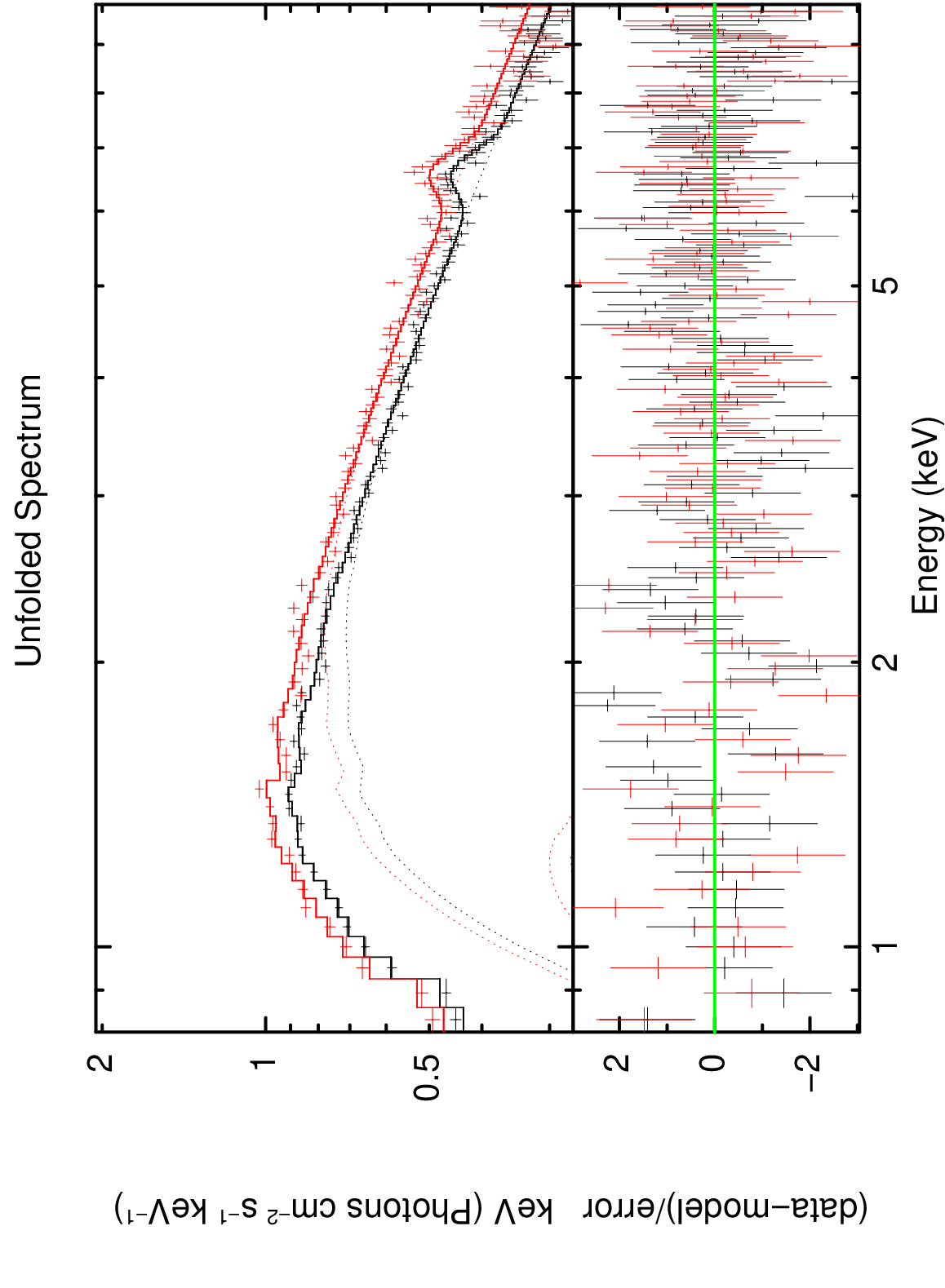}
}
\vspace{2mm}
\centering
\rotatebox{-90}{
    \includegraphics[width=0.75\linewidth]{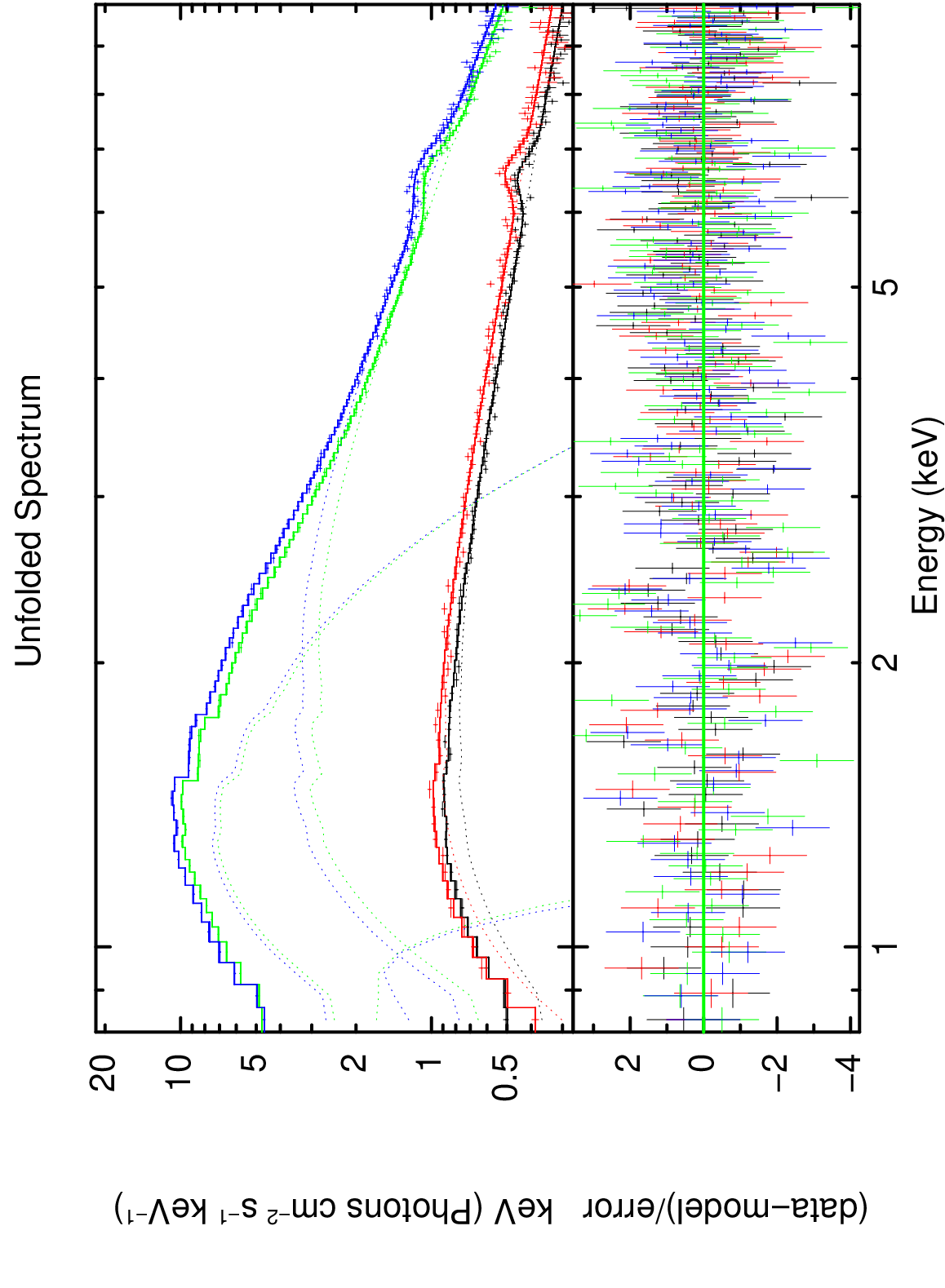}
}

\caption{$Top ~panel$: The 0.8-10 keV XSPECT spectrum of Cyg~X--1 from the observation XP2, fitted with the \texttt{tbabs*edge*edge(diskbb+gauss+gauss+nthcomp)}model. The black data points represent the 2$^\circ\times$2$^\circ$ FoV detectors, whereas the red data points correspond to the 3$^\circ\times$3$^\circ$ FoV detectors. $Bottom~panel$: The energy spectra of Cyg X-1 from the hard (XP2) and intermediate (XP52) states. In XP2 observation, the black and red spectra correspond to the 2$^\circ\times$2$^\circ$ and 3$^\circ\times$3$^\circ$ detectors, respectively. In XP52 observation, the green and blue spectra correspond to the 2$^\circ\times$2$^\circ$ and 3$^\circ\times$3$^\circ$ FoV detectors, respectively.}

\label{fig:lc_hid}
\end{figure}

We modelled the spectra of Cyg X-1 using the composite model $\texttt{tbabs*edge*edge(diskbb+gauss+gauss+nthcomp})$ in XSPEC. A representative fit using the above model is shown in the top panel of Figure \ref{fig:lc_hid}. Absorption was incorporated using the T\"ubingen--Boulder absorption model \citep[\texttt{tbabs};][]{2000ApJ...542..914W}, adopting the default solar abundance table \citep[angr;][]{1989GeCoA..53..197A}. 
The multicolour disc blackbody component \citep[\texttt{diskbb};][]{1984PASJ...36..741M} represents the thermal emission from the accretion disc, while the thermal Comptonisation component \citep[\texttt{nthcomp}; ][]        {1996MNRAS.283..193Z} describes the inverse Compton scattering of soft seed photons by a hot electron plasma. During spectral fitting, we assumed that seed photons for Comptonisation are supplied by the accretion disc; hence, we tied the inner disc temperature ($kT_{in}$) to the seed photon temperature. Since the XSPECT data do not have broadband coverage, we fixed the electron temperature ($kT_{\mathrm{e}}$) at 100 keV. The emission lines resulting from fluorescence when hard X-ray photons irradiate the relatively cool material in the accretion disc are modelled as a Gaussian profile. The Fe K$\alpha$ line feature identified at $\sim 6.4$ keV in the spectrum is phenomenologically modelled with a Gaussian component \citep{Fabian1989,2007ARA&A..45..441M}. For bright sources, it is advisable to incorporate additional components associated with the Aluminium and Silicon K-absorption edges \citep[see ][]{2025JATIS..11d4007C}. Consequently, two edge components around $\sim$1.5 and $\sim$1.75 keV were included during the spectral fitting process. Furthermore, a Gaussian component was introduced at $\sim 0.8$ keV to address residual features in the soft X-ray region (Private Communication with XSPECT Team). In many spectra, the line width of the Gaussian component is not constrained; hence, we fixed the parameter. We emphasise that these three model components are introduced to improve the spectral fit and reduce the residuals, and they are not used in the physical interpretation of the source spectrum. These features are listed in Table \ref{tab 2}. To account for calibration uncertainties, a systematic uncertainty of 2\% was added in the energy range of 1.2--1.8 keV \citep[see ][]{2025JATIS..11d4007C,2025MNRAS.543.3754S}. The spectra of the $2^{\circ}\times2^{\circ}$ and $3^{\circ}\times3^{\circ}$ FoV detectors were fitted simultaneously. To account for uncertainties in the detector energy calibration, we performed the gain correction using the \texttt{gain fit} command.  The gain slope is fixed to 1, while the gain offset was allowed to vary during the fit. A cross-calibration constant was included, which is fixed to unity for the $2^{\circ}\times2^{\circ}$ spectrum while allowed to vary for the $3^{\circ}\times3^{\circ}$ spectrum. The parameter errors were calculated using the {\it error} command in XSPEC at the 90\% confidence level. 

The apparent inner disc radius ($r_{in}$) was calculated using the normalization of the \texttt{diskbb} component ($N_{\rm disc}$) following the equation 

\begin{equation}
N_{\rm disc} =
\left(
\frac{r_{\rm in}/\mathrm{km}}
{D/(10\,\mathrm{kpc})}
\right)^2
\cos i,
\end{equation}

where $i$ is the angle of inclination of the system and $D$ is the distance in units of 10 kpc. For the computation of $r_{in}$, we used an inclination angle of $i = 27.5^{\circ}$ and a distance of $2.22$ kpc \citep{2021Sci...371.1046M}. We have calculated the corrected inner disc radius ($R_{in}$) by applying the corrections prescribed by \cite{1998PASJ...50..667K} and \cite{2000ApJ...535..632M}. In addition, to account for the spectral hardening, we used a multiplicative correction factor of 1.7 \citep{1995ApJ...445..780S}. We used the convolution model \texttt{cflux} to determine the Comptonised flux and the unabsorbed total flux in the energy range 0.8--10 keV, then estimated the Eddington ratio for all observations. The accretion luminosity is calculated as,

\begin{equation}
L = 4\pi d^{2}F,
\end{equation}

The Eddington luminosity is given by

\begin{equation}
L_{\rm Edd} = 1.26 \times 10^{38}
\left(\frac{M_{\rm BH}}{M_\odot}\right)
\ \mathrm{erg\ s^{-1}},
\end{equation}

where the BH mass is $21.2\,M_{\odot}$ \citep{2021Sci...371.1046M}, and the Eddington ratio \citep{1926ics..book.....E} is defined as

\begin{equation}
\lambda_{\rm Edd} = \frac{L}{L_{\rm Edd}}.
\end{equation}

The best-fit spectral parameters obtained for each observation are listed in Table~\ref{tab 2}.

\section{Results}

\begin{figure*}
    \centering
    \includegraphics[width=2.1\columnwidth]{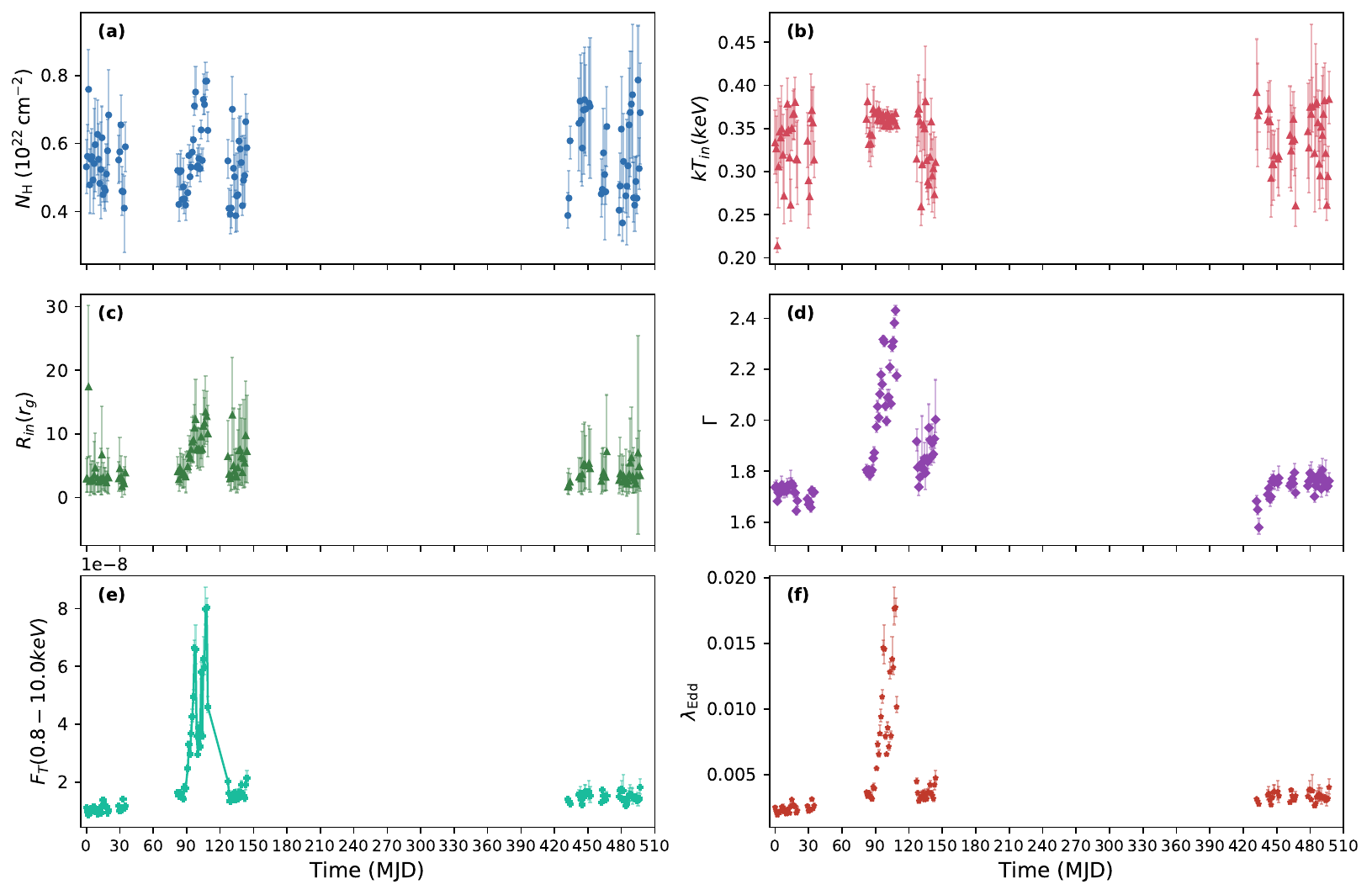}
    \caption{Temporal evolution of spectral parameters of Cyg X-1 obtained from spectral fitting using the model \texttt{tbabs*edge*edge(diskbb+gauss+gauss+nthcomp)}. The time axis is shown in days relative to the reference epoch MJD\,60474. The different panels are: a) the hydrogen column density ($N_{\rm H})$, b) the inner disc temperature ($kT_{\rm in}$), c) the corrected inner disc radius ($R_{\rm in}$), d) the photon index ($\Gamma$), e) the total unabsorbed flux ($F_T$) in the 0.8--10 keV energy (The solid line used to show the double peak structure), f) the Eddington ratio ($\lambda_{\rm Edd}$).}
    \label{multiplot nthcomp}
\end{figure*}

We modelled the XSPECT spectra in the 0.8--10~keV energy range using a multicolour disc blackbody combined with a thermal Comptonisation model and a Gaussian component. The temporal evolution of the spectral parameters is shown in Figure~\ref{multiplot nthcomp}. The photon index ($\Gamma$) is in the range of $\sim1.6 - 1.8$ in the initial observations and increases to $\sim2.4$ when the intensity reaches the peak value. Then $\Gamma$ decreases to $\sim1.7$ in the last epochs. This variation indicates the state transition of Cyg X-1 during the XSPECT observations. The inner disc temperature ($kT_{in}$) varies between $\sim0.21$ and $0.39$ keV during the observations. As the intensity increases, $kT_{in}$ increases to a slightly higher value and remains in the 0.35-0.38 keV range. The estimated radius of the inner disc varies and is generally constrained to $1.6- 17.4 r_g$. This indicates that both the inner disc temperature and the disc radius change during the state transition. The hydrogen column density ($N_{\mathrm{H}}$) varies between the values $\sim (0.37 - 0.79) \times10^{22},\mathrm{cm^{-2}}$ during these observations. The flux in the 0.8 -- 10 keV energy band increases from $1.1\times10^{-8} \rm erg\ cm^{-2}\ s^{-1}$ to the first peak of $6.6 \times 10^{-8}\ \mathrm{erg\ cm^{-2}\ s^{-1}}$. We then observed a drop in flux to a value of $2.9 \times 10^{-8}\ \mathrm{erg\ cm^{-2}\ s^{-1}}$, followed by an increase to a second peak with a flux value of $8.0 \times 10^{-8}\ \mathrm{erg\ cm^{-2}\ s^{-1}}$, which indicates double flares during the transition, as shown in the bottom left panel of Figure \ref{multiplot nthcomp}. A similar double-peak structure has been observed in the variation of the photon index. It is interesting to note that the flux after the second flare is slightly higher than the flux values in the initial epochs before the first flare. During XSPECT observations, the source flux has varied by a factor of $\sim 9$, and the corresponding X-ray luminosity is in the range of $\sim(0.5 - 4.7)\times10^{37} \mathrm{erg\ s^{-1}}$. The estimated Eddington ratio ($\lambda_{Edd}$) varies between $\sim 1.9\times10^{-3}$ and $\sim 17.7\times10^{-3}$
.

\begin{figure*}
    \centering
    \includegraphics[width=0.48\textwidth]{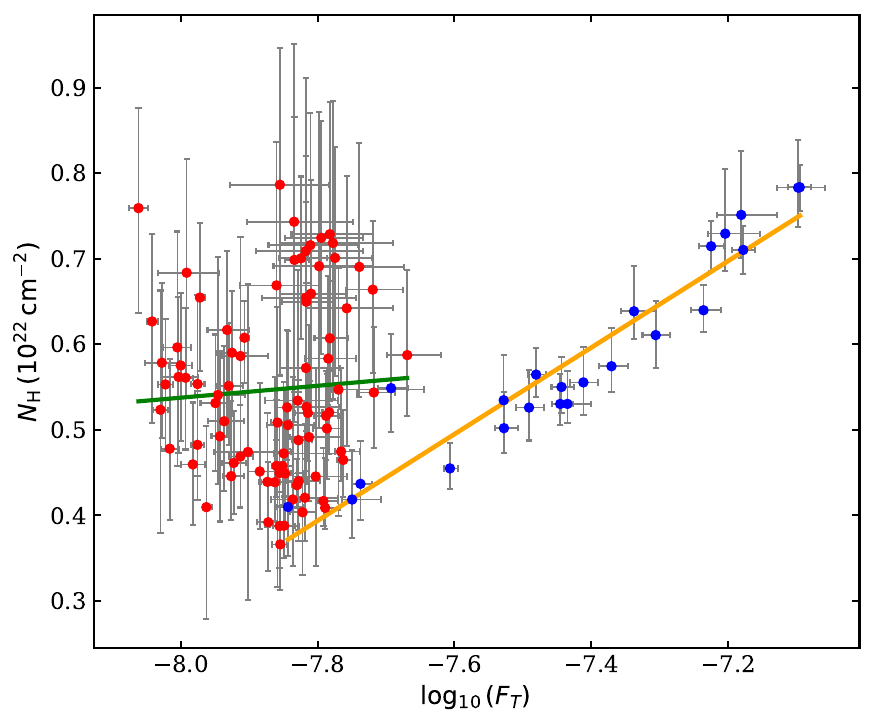}\hfill
    \includegraphics[width=0.48\textwidth]{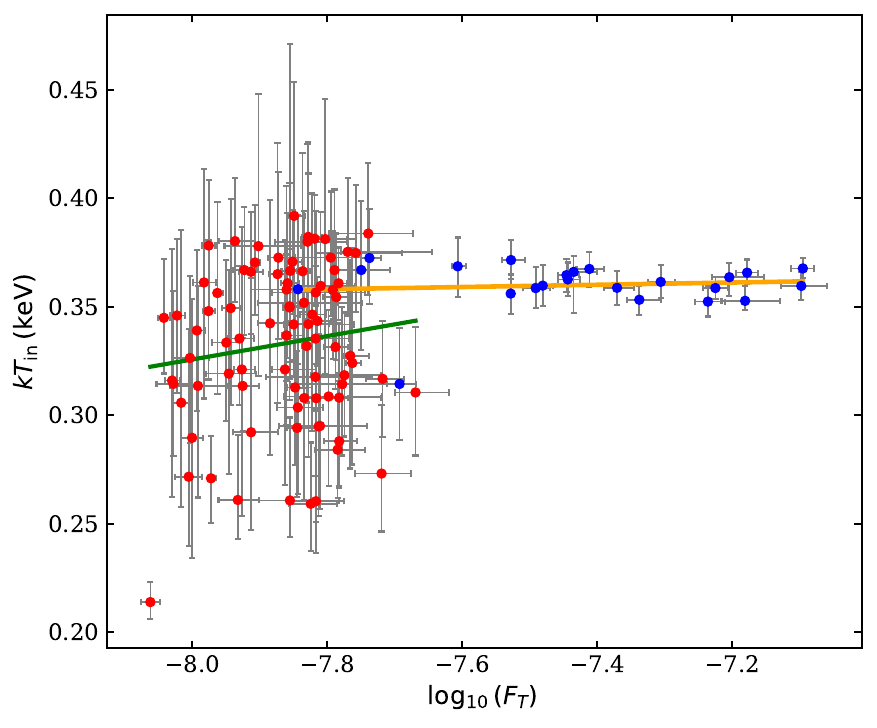}

    \vspace{0.5cm}

    \includegraphics[width=0.48\textwidth]{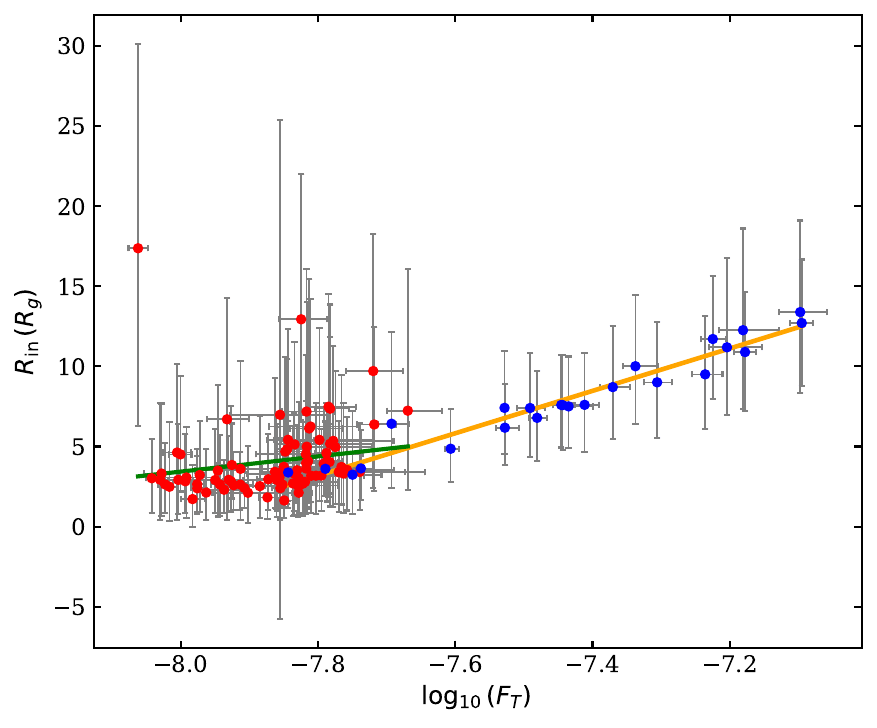}\hfill
    \includegraphics[width=0.48\textwidth]{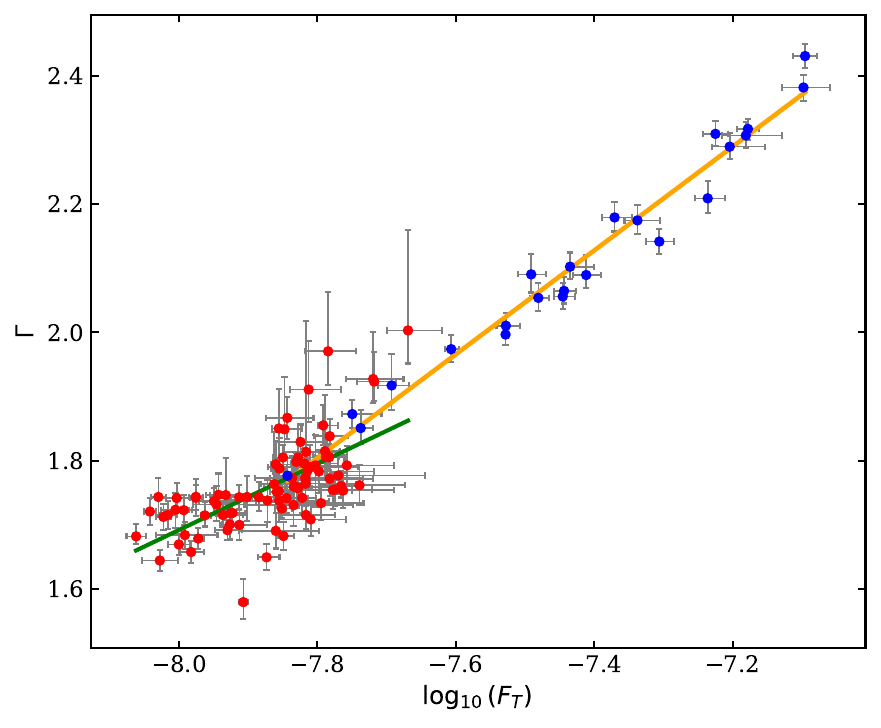}

    \vspace{0.5cm}

    \makebox[\linewidth][l]{%
        \includegraphics[width=0.48\textwidth]{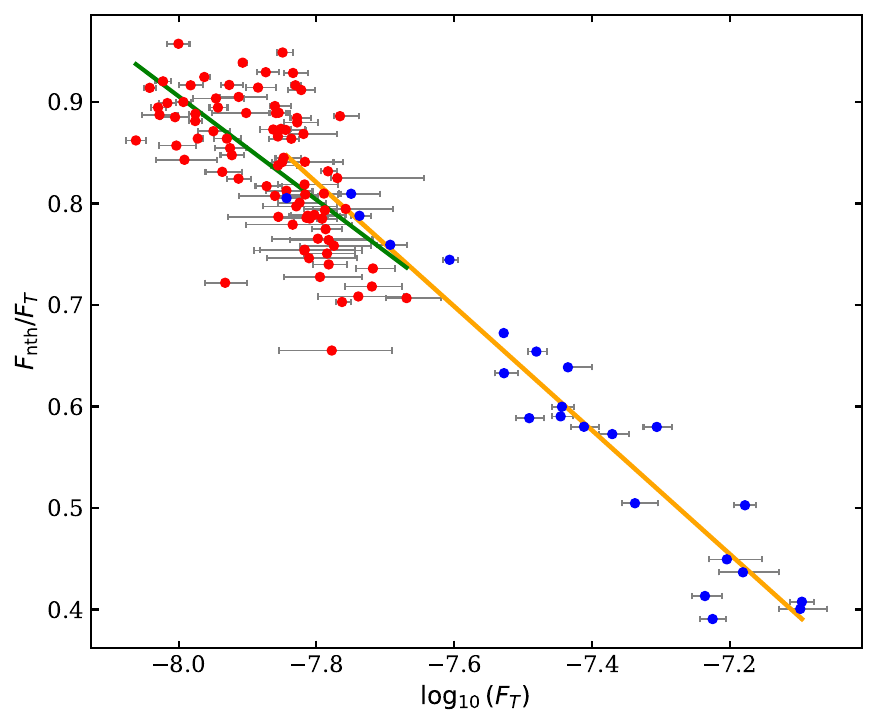}%
    }

  \caption{Correlation between the spectral parameters $N_{\rm H}$, $kT_{\rm in}$(top left and right panels), $R_{\rm in}$, $\Gamma$ (middle left and right panels) and $F_{nth}/F_{T}$ (bottom panel) with the unabsorbed flux. The parameters in the hard (red points) and intermediate (yellow points) states are fitted using a linear model. The green and yellow lines represent the linear model fit for the hard and intermediate states, respectively.}

    \label{corr1}
\end{figure*}

We searched for parameter correlations using the \texttt{tbabs*edge*edge(diskbb+gauss+gauss+nthcomp)} model, and they are given in Figure~\ref{corr1}. As the total flux increases, the power law index rises, and we observe a positive correlation between the two, indicative of a transition from the hard to the intermediate state. Based on the spectral evolution, we classify observations 
XP34 to XP58 as belonging to the intermediate state (based on the flux and spectral parameters), with the spectral parameters exhibiting distinct correlation patterns compared to the hard state observations (see Figure~\ref{corr1}). We also fitted the parameters in the hard and intermediate states with
a linear model of the form $y = mF + c$,
where y represents the parameter of interest, F denotes the flux, m represents the slope, and c denotes the intercept. For $\Gamma$, we observed a positive correlation in both the hard and intermediate states, with different slopes. The inner disc temperature increases from $\sim 0.21$ keV to $\sim 0.38$ keV as the flux increases. However, $\rm kT_{in}$ exhibits marginal correlations in the hard (positive correlation) and intermediate (negative correlation) states. The $N_{H}$ values exhibit marginal positive correlation in the hard state, whereas they show a strong positive correlation with flux in the intermediate state. The inner disc radius is positively correlated with flux in the hard and intermediate states. We also checked the relative contributions of the disc and the corona throughout evolution (see Figure \ref{corr1}). At lower flux levels, the Comptonisation component dominates, while at higher flux levels, the disc dominates. In addition, we observed changes in the spectral shape (see the bottom panel of Figure \ref{fig:lc_hid}) as the source evolved, further confirming the spectral variability of Cyg X-1. To assess the strength of the correlations among the parameters, we used the Spearman rank correlation test. We performed the correlation test on the hard state, intermediate state and total data. The correlation test results validate the observed positive and negative correlations between the parameters. The statistical significance of the correlation test is determined by the corresponding $p$-values. If the $p$-value is 0.05 or less, the correlation is considered significant. In the correlation plots, we observed some outliers in parameters, particularly in $N_{H}$ and $R_{g}$. These elevated parameters are from the initial observations conducted in June - July 2024, when the HR was significantly high, and these observations require further investigation using more complex models. The linear fit parameters and correlation coefficients for different spectral parameters are given in Table \ref{tab:corr_linfit}. 

The time evolution of the flux and other parameters clearly indicates two peaks in the intermediate state. We further examined the double-peak region by plotting correlations among the parameters. There is no significant difference in parameter correlations between the first and second peaks, and there is no indication of a change in spectral shape between the two peaks. However, we noticed that the Comptonisation contribution varies between $\sim 44\%$ and $\sim 81\%$ during the first flare, while in the second flare it changes between $\sim 39\%$ to $\sim 82\%$.

\clearpage

\begin{table*}
    
\centering  

\rotatebox{90}{%
\begin{minipage}{\textheight}
\centering
\scriptsize
\setlength{\tabcolsep}{2.2pt}
\renewcommand{\arraystretch}{1.9}

\vspace*{-0.20cm}

\caption{The best-fit parameters obtained from spectral fitting using \texttt{tbabs*edge*edge(diskbb + gauss + gauss + nthcomp)}. $N_{\rm H}$ is the local absorption, $edgeE_1$ and $\tau_{\max,1}$ are the threshold energy and the maximum optical depth at the threshold of the first edge component, $edgeE_2$ and $\tau_{\max,2}$ are the threshold energy and the maximum optical depth at the threshold of the second edge component, $kT_{\rm in}$ is the inner disc temperature, $N_{\rm disc}$ is the normalization of the DISKBB component, $R_{\rm in}$ is the corrected inner radius of the accretion disc, $lineE_1$, $\sigma_1$ and $N_{\rm gauss_1}$ are the line energy, Gaussian line width and the normalization of the first Gaussian component, respectively, $lineE_2$, $\sigma_2$ and $N_{\rm gauss_2}$ are the line  energy, Gaussian line width and the normalization of the second Gaussian component, respectively, $\Gamma$ is the photon index, $N_{\rm nth}$ is the normalisation of the \texttt{nthComp} component, $F_{\rm T}$ is the total unabsorbed flux in the 0.8--10 keV energy band in units of $10^{-9}\,\mathrm{erg\,cm^{-2}\,s^{-1}}$, $F_{\rm nth}$ is the unabsorbed flux of the \texttt{nthComp} component in units of $10^{-9}\,\mathrm{erg\,cm^{-2}\,s^{-1}}$, $L$ is the source luminosity in units of $10^{36}\,\mathrm{erg\,s^{-1}}$, $\lambda_{\rm Edd}$ is the Eddington ratio, and $\chi^{2}/\mathrm{dof}$ denotes the $\chi^{2}$ value and the corresponding degrees of freedom. The electron temperature of the Comptonising corona is fixed at 100 keV.'$f$' represents the fixed parameter.}
\label{tab 2}

\begin{tabular}{cccccccccccccccccccccc}

\toprule
OBSID &
$N_{\rm H}$ &
$edgeE_1$ &
$\tau_{\max,1}$ &
$edgeE_2$ &
$\tau_{\max,2}$ &
$kT_{\rm in}$ &
$N_{\rm disc}$ &
$R_{\rm in}$ &
$lineE_1$ &
$\sigma_1$ &
$N_{\rm gauss1}$ &
$lineE_2$ &
$\sigma_2$ &
$N_{\rm gauss2}$ &
$\Gamma$ &
$N_{\rm nth}$ &
$F_{\rm T}$ &
$F_{\rm nth}$ &
$L$ &
$\lambda_{\rm Edd}$ &
$\chi^2$/dof \\
&
($10^{22}\,\mathrm{cm^{-2}}$) &
(keV) &
&
(keV) &
&
(keV) &
($10^4$) &
($r_{\rm g}$) &
(keV) &
&
&
(keV) &
 &
 ($10^{-3}$)&
&
&
 &
 &
 &
($10^{-3}$) &
\\
\midrule
XP1 & $0.53^{+0.08}_{-0.08}$ & $1.75(f)$ & $0.02^{+0.03}_{-0.02}$ & $1.52^{+0.03}_{-0.03}$ & $0.09^{+0.03}_{-0.03}$ & $0.33^{+0.04}_{-0.04}$ & $1.28^{+1.53}_{-0.65}$ & $2.91^{+3.18}_{-2.08}$ & $0.80(f)$ & $0.10^{+0.02}_{-0.03}$ & $0.13^{+0.13}_{-0.10}$ & $6.58^{+0.01}_{-0.33}$ & $0.33^{+0.10}_{-0.08}$ & 
$8.06^{+1.89}_{-1.64}$ &
$1.74^{+0.02}_{-0.02}$ & $1.59^{+0.10}_{-0.10}$ & $11.23^{+0.64}_{-0.55}$ & $9.79^{+0.10}_{-0.10}$ & $6.62^{+0.38}_{-0.32}$ & $2.48^{+0.14}_{-0.12}$ & $222.4/230$ \\
XP2 & $0.56^{+0.09}_{-0.09}$ & $1.75(f)$ & $0.03^{+0.03}_{-0.02}$ & $1.50(f)$ & $0.08^{+0.03}_{-0.03}$ & $0.33^{+0.04}_{-0.04}$ & $1.29^{+1.86}_{-0.69}$ & $2.92^{+3.50}_{-2.14}$ & $0.80(f)$ & $0.10^{+0.02}_{-0.02}$ & $0.17^{+0.16}_{-0.11}$ & $6.58^{+0.07}_{-0.07}$ & $0.30^{+0.13}_{-0.11}$ & 
$6.43^{+1.98}_{-1.67}$ &
$1.74^{+0.02}_{-0.02}$ & $1.42^{+0.10}_{-0.09}$ & $9.93^{+0.67}_{-0.56}$ & $8.51^{+0.12}_{-0.09}$ & $5.85^{+0.40}_{-0.33}$ & $2.19^{+0.15}_{-0.12}$ & $242.0/227$ \\
XP3 & $0.76^{+0.12}_{-0.12}$ & $1.75(f)$ & $0.02^{+0.03}_{-0.02}$ & $1.50(f)$ & $0.04^{+0.04}_{-0.03}$ & $0.21^{+0.01}_{-0.01}$ & $45.80^{+24.74}_{-18.67}$ & $17.38^{+12.77}_{-11.10}$ & $0.80(f)$ & $0.12^{+0.01}_{-0.01}$ & $1.71^{+1.34}_{-0.92}$ & $6.40(f)$ & $0.50(f)$ & $1.68^{+0.02}_{-0.01}$ & 
$5.58^{+1.48}_{-1.44}$ &
$1.30^{+0.03}_{-0.03}$ & $8.67^{+0.29}_{-0.27}$ & $7.48^{+0.07}_{-0.07}$ & $5.11^{+0.17}_{-0.16}$ & $1.91^{+0.07}_{-0.06}$ & $289.5/229$ \\
XP4 & $0.48^{+0.11}_{-0.08}$ & $1.77^{+0.13}_{-0.07}$ & $0.04^{+0.03}_{-0.03}$ & $1.52^{+0.05}_{-0.05}$ & $0.05^{+0.03}_{-0.03}$ & $0.31^{+0.08}_{-0.05}$ & $0.94^{+2.47}_{-0.71}$ & $2.49^{+4.03}_{-2.16}$ & $0.80(f)$ & $0.10(f)$ & $<0.14$ & $6.57^{+0.08}_{-0.07}$ & $0.31^{+0.15}_{-0.12}$ & 
$6.09^{+2.02}_{-1.47}$ &
$1.72^{+0.02}_{-0.02}$ & $1.40^{+0.10}_{-0.10}$ & $9.63^{+0.29}_{-0.27}$ & $8.66^{+0.08}_{-0.09}$ & $5.68^{+0.17}_{-0.16}$ & $2.13^{+0.06}_{-0.06}$ & $264.4/227$ \\
XP5 & $0.55^{+0.08}_{-0.08}$ & $1.75(f)$ & $0.03^{+0.03}_{-0.03}$ & $1.51^{+0.02}_{-0.02}$ & $0.10^{+0.03}_{-0.03}$ & $0.35^{+0.04}_{-0.04}$ & $1.05^{+1.02}_{-0.49}$ & $2.63^{+2.60}_{-1.79}$ & $0.80(f)$ & $0.10^{+0.02}_{-0.02}$ & $0.22^{+0.15}_{-0.11}$ & $6.67^{+0.08}_{-0.07}$ & $0.28^{+0.11}_{-0.07}$ & 
$5.69^{+1.63}_{-1.31}$ &
$1.71^{+0.02}_{-0.02}$ & $1.38^{+0.09}_{-0.08}$ & $9.49^{+0.26}_{-0.24}$ & $8.74^{+0.10}_{-0.10}$ & $5.60^{+0.15}_{-0.14}$ & $2.10^{+0.06}_{-0.05}$ & $319.2/229$ \\
XP6 & $0.56^{+0.08}_{-0.08}$ & $1.75(f)$ & $0.04^{+0.03}_{-0.03}$ & $1.50^{+0.02}_{-0.02}$ & $0.10^{+0.03}_{-0.03}$ & $0.34^{+0.04}_{-0.04}$ & $1.21^{+1.30}_{-0.59}$ & $2.83^{+2.93}_{-1.97}$ & $0.80(f)$ & $0.10^{+0.02}_{-0.02}$ & $0.20^{+0.16}_{-0.12}$ & $6.61^{+0.12}_{-0.10}$ & $0.36^{+0.23}_{-0.16}$ & 
$5.58^{+2.65}_{-1.94}$ &
$1.72^{+0.02}_{-0.02}$ & 
$1.47^{+0.10}_{-0.09}$ & $10.16^{+0.27}_{-0.24}$ & $9.15^{+0.09}_{-0.09}$ & $5.99^{+0.16}_{-0.14}$ & $2.24^{+0.06}_{-0.05}$ & $323.5/228$ \\
XP7 & $0.49^{+0.10}_{-0.10}$ & $1.75(f)$ & $0.04^{+0.03}_{-0.03}$ & $1.50(f)$ & $0.08^{+0.04}_{-0.04}$ & $0.35^{+0.05}_{-0.04}$ & $1.05^{+1.45}_{-0.61}$ & $2.63^{+3.09}_{-2.00}$ & $0.80(f)$ & $0.10(f)$ & $<0.28$ & $6.62^{+0.11}_{-0.10}$ & $0.44^{+0.21}_{-0.15}$ &
$12.00^{+4.75}_{-3.48}$ &
$1.75^{+0.03}_{-0.03}$ & $1.65^{+0.14}_{-0.15}$ & $11.41^{+0.37}_{-0.32}$ & $10.20^{+0.15}_{-0.15}$ & $6.73^{+0.22}_{-0.19}$ & $2.52^{+0.08}_{-0.07}$ & $274.9/221$ \\
XP8 & $0.54^{+0.16}_{-0.10}$ & $1.75(f)$ & $0.03^{+0.04}_{-0.03}$ & $1.51^{+0.03}_{-0.02}$ & $0.10^{+0.05}_{-0.04}$ & $0.32^{+0.05}_{-0.05}$ & $1.85^{+4.31}_{-1.24}$ & $3.49^{+5.33}_{-2.86}$ & $0.80(f)$ & $0.12^{+0.04}_{-0.06}$ & $0.28^{+0.75}_{-0.25}$ & $6.44^{+0.06}_{-0.06}$ & $0.12^{+0.07}_{-0.05}$ &
$3.53^{+1.25}_{-1.13}$ &
$1.73^{+0.03}_{-0.03}$ & $1.68^{+0.14}_{-0.07}$ & $11.33^{+1.10}_{-0.84}$ & $10.24^{+0.12}_{-0.12}$ & $6.68^{+0.65}_{-0.50}$ & $2.50^{+0.24}_{-0.19}$ & $251.7/222$ \\
XP9 & $0.60^{+0.14}_{-0.14}$ & $1.75(f)$ & $0.02^{+0.04}_{-0.02}$ & $1.56^{+0.07}_{-0.07}$ & $0.06^{+0.03}_{-0.03}$ & $0.27^{+0.07}_{-0.03}$ & $3.24^{+4.60}_{-2.67}$ & $4.62^{+5.51}_{-4.19}$ & $0.80(f)$ & $0.10(f)$ & $0.22^{+0.36}_{-0.19}$ & $6.54^{+0.25}_{-0.24}$ & $0.50(f)$ &$5.37^{+1.93}_{-1.94}$ & $1.72^{+0.03}_{-0.03}$ & $1.50^{+0.10}_{-0.14}$ & $9.88^{+0.47}_{-0.46}$ & $8.75^{+0.15}_{-1.29}$ & $5.83^{+0.28}_{-0.27}$ & $2.18^{+0.10}_{-0.10}$ & $271.2/221$ \\
XP10 & $0.63^{+0.10}_{-0.12}$ & $1.73^{+0.05}_{-0.04}$ & $0.05^{+0.03}_{-0.03}$ & $1.49^{+0.03}_{-0.03}$ & $0.10^{+0.03}_{-0.04}$ & $0.34^{+0.03}_{-0.03}$ & $1.38^{+0.91}_{-0.71}$ & $3.02^{+2.45}_{-2.16}$ & $0.80(f)$ & $0.15^{+0.01}_{-0.01}$ & $0.84^{+0.62}_{-0.47}$ & $6.57^{+0.06}_{-0.06}$ & $0.26^{+0.07}_{-0.06}$ & 
$5.37^{+1.25}_{-1.13}$ &
$1.72^{+0.02}_{-0.02}$ & $1.34^{+0.04}_{-0.08}$ & $9.08^{+0.18}_{-0.17}$ & $8.30^{+0.08}_{-0.09}$ & $5.35^{+0.11}_{-0.10}$ & $2.00^{+0.04}_{-0.04}$ & $290.4/229$ \\

XP11 & $0.55^{+0.10}_{-0.11}$ & $1.77^{+0.05}_{-0.04}$ & $0.07^{+0.03}_{-0.03}$ & $1.51^{+0.02}_{-0.02}$ & $0.13^{+0.03}_{-0.03}$ & $0.38^{+0.03}_{-0.03}$ & $0.86^{+0.63}_{-0.39}$ & $2.39^{+2.04}_{-1.60}$ & $0.80(f)$ & $0.17^{+0.02}_{-0.01}$ & $0.61^{+0.54}_{-0.38}$ & $6.64^{+0.12}_{-0.11}$ & $0.44^{+0.22}_{-0.23}$ &
$8.02^{+3.38}_{-3.14}$ &
$1.74^{+0.03}_{-0.03}$ & $1.47^{+0.10}_{-0.10}$ & $10.58^{+0.25}_{-0.23}$ & $9.40^{+0.09}_{-0.09}$ & $6.24^{+0.15}_{-0.13}$ & $2.34^{+0.05}_{-0.05}$ & $249.1/230$ \\
XP12 & $0.48^{+0.06}_{-0.06}$ & $1.75^{+0.06}_{-0.05}$ & $0.04^{+0.02}_{-0.02}$ & $1.52^{+0.02}_{-0.02}$ & $0.10^{+0.03}_{-0.03}$ & $0.35^{+0.03}_{-0.03}$ & $1.06^{+0.74}_{-0.45}$ & $2.64^{+2.21}_{-1.72}$ & $0.80(f)$ & $0.11^{+0.03}_{-0.03}$ & $0.13^{+0.10}_{-0.08}$ & $6.65^{+0.07}_{-0.07}$ & $0.36^{+0.14}_{-0.09}$ &
$7.68^{+2.19}_{-1.64}$ &
$1.74^{+0.02}_{-0.02}$ & $1.50^{+0.09}_{-0.09}$ & $10.57^{+0.23}_{-0.21}$ & $9.32^{+0.08}_{-0.08}$ & $6.23^{+0.13}_{-0.12}$ & $2.33^{+0.05}_{-0.05}$ & $320.2/231$ \\
XP13 & $0.52^{+0.14}_{-0.14}$ & $1.79^{+0.11}_{-0.09}$ & $0.05^{+0.03}_{-0.03}$ & $1.52^{+0.05}_{-0.05}$ & $0.06^{+0.04}_{-0.04}$ & $0.32^{+0.06}_{-0.05}$ & $1.30^{+3.48}_{-0.97}$ & $2.93^{+4.79}_{-2.52}$ & $0.80(f)$ & $0.16^{+0.87}_{-0.16}$ & $<0.77$ & $6.73^{+0.16}_{-0.18}$ & $0.66^{+0.31}_{-0.21}$ & 
$7.61^{+4.16}_{-2.57}$ &
$1.74^{+0.03}_{-0.03}$ & $1.40^{+0.12}_{-0.13}$ & $9.34^{+0.26}_{-0.23}$ & $8.35^{+0.08}_{-0.08}$ & $5.51^{+0.15}_{-0.14}$ & $2.06^{+0.06}_{-0.05}$ & $256.0/229$ \\
XP14 & $0.62^{+0.09}_{-0.13}$ & $1.75(f)$ & $0.03^{+0.03}_{-0.02}$ & $1.53^{+0.04}_{-0.04}$ & $0.04^{+0.03}_{-0.02}$ & $0.26^{+0.03}_{-0.02}$ & $6.80^{+8.73}_{-5.99}$ & $6.70^{+7.59}_{-6.29}$ & $0.80(f)$ & $0.10^{+0.03}_{-0.01}$ & $0.36^{+0.38}_{-0.19}$ & $6.45^{+0.25}_{-0.32}$ & $1.06^{+0.83}_{-0.64}$ &
$14.70^{+25.32}_{-8.75}$ &
$1.75^{+0.06}_{-0.03}$ & $1.72^{+0.09}_{-0.10}$ & $11.69^{+0.89}_{-0.74}$ & $8.44^{+0.52}_{-0.56}$ & $6.89^{+0.53}_{-0.44}$ & $2.58^{+0.20}_{-0.16}$ & $263.3/231$ \\
XP15 & $0.45^{+0.06}_{-0.02}$ & $1.75(f)$ & $0.02^{+0.02}_{-0.02}$ & $1.52^{+0.03}_{-0.03}$ & $0.06^{+0.02}_{-0.02}$ & $0.35^{+0.03}_{-0.03}$ & $1.44^{+0.89}_{-0.48}$ & $3.08^{+2.43}_{-1.78}$ & $0.80(f)$ & $0.10(f)$ & $<0.10$ & $6.57^{+0.10}_{-0.08}$ & $0.41^{+0.29}_{-0.16}$ & 
$8.29^{+4.56}_{-2.50}$ &
$1.75^{+0.02}_{-0.02}$ & $1.99^{+0.11}_{-0.10}$ & $13.94^{+0.53}_{-0.19}$ & $12.07^{+0.14}_{-0.15}$ & $8.22^{+0.31}_{-0.11}$ & $3.08^{+0.12}_{-0.04}$ & $328.1/237$ \\
XP16 & $0.47^{+0.06}_{-0.06}$ & $1.75(f)$ & $0.04^{+0.02}_{-0.03}$ & $1.52^{+0.02}_{-0.02}$ & $0.11^{+0.02}_{-0.02}$ & $0.37^{+0.03}_{-0.03}$ & $1.04^{+0.65}_{-0.38}$ & $2.62^{+2.07}_{-1.58}$ & $0.80(f)$ & $0.11^{+0.03}_{-0.03}$ & $0.13^{+0.11}_{-0.09}$ & $6.67^{+0.07}_{-0.06}$ & $0.36^{+0.10}_{-0.08}$ & 
$8.47^{+1.91}_{-1.62}$ &
$1.74^{+0.02}_{-0.02}$ & $1.65^{+0.09}_{-0.09}$ & $12.22^{+0.53}_{-0.47}$ & $10.07^{+0.45}_{-0.31}$ & $7.21^{+0.31}_{-0.28}$ & $2.70^{+0.12}_{-0.10}$ & $317.7/233$ \\
XP17 & $0.46^{+0.06}_{-0.06}$ & $1.75(f)$ & $0.04^{+0.02}_{-0.03}$ & $1.53^{+0.02}_{-0.02}$ & $0.09^{+0.02}_{-0.02}$ & $0.37^{+0.03}_{-0.03}$ & $1.01^{+0.66}_{-0.37}$ & $2.58^{+2.08}_{-1.56}$ & $0.80(f)$ & $0.13^{+0.05}_{-0.03}$ & $0.12^{+0.11}_{-0.09}$ & $6.59^{+0.06}_{-0.06}$ & $0.31^{+0.13}_{-0.09}$ &
$7.67^{+2.22}_{-1.76}$ &
$1.72^{+0.02}_{-0.02}$ & $1.58^{+0.09}_{-0.09}$ & $11.95^{+0.51}_{-0.44}$ & $10.13^{+0.15}_{-0.16}$ & $7.05^{+0.30}_{-0.26}$ & $2.64^{+0.11}_{-0.10}$ & $301.7/232$ \\
XP18 & $0.51^{+0.09}_{-0.08}$ & $1.75(f)$ & $0.05^{+0.03}_{-0.03}$ & $1.54^{+0.03}_{-0.02}$ & $0.09^{+0.03}_{-0.03}$ & $0.38^{+0.03}_{-0.03}$ & $0.80^{+0.51}_{-0.33}$ & $2.30^{+1.84}_{-1.47}$ & $0.80(f)$ & $0.20^{+0.06}_{-0.02}$ & $0.43^{+0.38}_{-0.25}$ & $6.59^{+0.06}_{-0.06}$ & $0.24^{+0.06}_{-0.05}$ & 
$5.09^{+1.16}_{-1.07}$ &
$1.72^{+0.02}_{-0.02}$ & $1.48^{+0.08}_{-0.08}$ & $11.57^{+0.81}_{-0.63}$ & $9.62^{+0.18}_{-0.14}$ & $6.82^{+0.48}_{-0.37}$ & $2.55^{+0.18}_{-0.14}$ & $278.9/232$ \\
XP19 & $0.58^{+0.09}_{-0.09}$ & $1.75(f)$ & $0.06^{+0.03}_{-0.03}$ & $1.53^{+0.04}_{-0.04}$ & $0.05^{+0.03}_{-0.03}$ & $0.31^{+0.04}_{-0.03}$ & $1.66^{+2.90}_{-1.07}$ & $3.31^{+4.38}_{-2.66}$ & $0.80(f)$ & $0.11^{+0.02}_{-0.02}$ & $0.17^{+0.14}_{-0.10}$ & $6.55^{+0.07}_{-0.07}$ & $0.21^{+0.08}_{-0.07}$ &
$3.39^{+1.02}_{-0.93}$ &
$1.64^{+0.02}_{-0.02}$ & $1.24^{+0.06}_{-0.07}$ & $9.38^{+0.58}_{-0.53}$ & $8.32^{+0.10}_{-0.10}$ & $5.53^{+0.34}_{-0.31}$ & $2.07^{+0.13}_{-0.12}$ & $279.6/229$ \\
XP20 & $0.68^{+0.13}_{-0.15}$ & $1.75^{+0.05}_{-0.05}$ & $0.06^{+0.03}_{-0.03}$ & $1.49^{+0.05}_{-0.04}$ & $0.07^{+0.04}_{-0.04}$ & $0.31^{+0.05}_{-0.05}$ & $1.42^{+1.54}_{-0.95}$ & $3.06^{+3.18}_{-2.51}$ & $0.80(f)$ & $0.15^{+0.02}_{-0.02}$ & $0.65^{+0.67}_{-0.42}$ & $6.54^{+0.09}_{-0.08}$ & $0.30^{+0.13}_{-0.09}$ &
$4.42^{+1.51}_{-1.22}$ &
$1.68^{+0.02}_{-0.02}$ & $1.36^{+0.08}_{-0.09}$ & $10.20^{+1.17}_{-0.94}$ & $8.60^{+0.12}_{-0.12}$ & $6.01^{+0.69}_{-0.55}$ & $2.25^{+0.26}_{-0.21}$ & $264.2/228$ \\
XP21 & $0.55^{+0.07}_{-0.07}$ & $1.75(f)$ & $0.02^{+0.02}_{-0.02}$ & $1.51^{+0.03}_{-0.02}$ & $0.05^{+0.02}_{-0.02}$ & $0.34^{+0.03}_{-0.03}$ & $1.29^{+1.13}_{-0.59}$ & $2.92^{+2.73}_{-1.97}$ & $0.80(f)$ & $0.11^{+0.02}_{-0.02}$ & $0.15^{+0.13}_{-0.10}$ & $6.54^{+0.05}_{-0.05}$ & $0.23^{+0.07}_{-0.06}$ &
$5.59^{+1.22}_{-1.10}$ &
$1.69^{+0.02}_{-0.02}$ & $1.59^{+0.08}_{-0.08}$ & $11.75^{+0.58}_{-0.48}$ & $10.15^{+0.07}_{-0.05}$ & $6.93^{+0.34}_{-0.28}$ & $2.59^{+0.13}_{-0.11}$ & $320.9/235$ \\
XP22 & $0.58^{+0.09}_{-0.09}$ & $1.75^{+0.04}_{-0.04}$ & $0.05^{+0.02}_{-0.02}$ & $1.50(f)$ & $0.04^{+0.03}_{-0.03}$ & $0.29^{+0.06}_{-0.06}$ & $3.08^{+3.61}_{-0.82}$ & $4.51^{+4.88}_{-2.32}$ & $0.80(f)$ & $0.12^{+0.03}_{-0.02}$ & $0.15^{+0.12}_{-0.09}$ & $6.58^{+0.08}_{-0.08}$ & $0.40^{+0.10}_{-0.08}$ &
$7.67^{+1.71}_{-1.51}$ &
$1.67^{+0.02}_{-0.02}$ & $1.51^{+0.09}_{-0.11}$ & $10.00^{+0.38}_{-0.37}$ & $9.57^{+0.13}_{-0.15}$ & $5.90^{+0.22}_{-0.22}$ & $2.21^{+0.08}_{-0.08}$ & $313.6/233$ \\
XP23 & $0.65^{+0.09}_{-0.09}$ & $1.75(f)$ & $0.05^{+0.04}_{-0.03}$ & $1.50(f)$ & $0.08^{+0.02}_{-0.02}$ & $0.27^{+0.02}_{-0.02}$ & $1.57^{+1.71}_{-0.81}$ & $3.22^{+3.36}_{-2.31}$ & $0.80(f)$ & $0.14^{+0.01}_{-0.02}$ & $1.38^{+0.91}_{-0.67}$ & $6.45^{+0.11}_{-0.12}$ & $0.50(f)$ & $8.54^{+1.43}_{-1.44}$ & $1.68^{+0.02}_{-0.02}$ & $1.80^{+0.06}_{-0.06}$ & $10.66^{+0.19}_{-0.11}$ & $9.21^{+0.49}_{-0.45}$ & $6.29^{+0.11}_{-0.07}$ & $2.35^{+0.04}_{-0.02}$ & $381.4/237$ \\
XP24 & $0.46^{+0.07}_{-0.07}$ & $1.76^{+0.05}_{-0.05}$ & $0.04^{+0.02}_{-0.02}$ & $1.51^{+0.03}_{-0.04}$ & $0.06^{+0.03}_{-0.03}$ & $0.36^{+0.05}_{-0.05}$ & $0.45^{+0.70}_{-0.45}$ & $1.71^{+2.14}_{-1.72}$ & $0.80(f)$ & $0.13^{+0.06}_{-0.03}$ & $0.09^{+0.09}_{-0.07}$ & $6.59^{+0.08}_{-0.07}$ & $0.30^{+0.14}_{-0.09}$ & 
$5.39^{+1.78}_{-1.37}$ &
$1.66^{+0.02}_{-0.02}$ & $1.41^{+0.10}_{-0.10}$ & $10.41^{+0.45}_{-0.39}$ & $9.54^{+0.19}_{-0.13}$ & $6.14^{+0.27}_{-0.23}$ & $2.30^{+0.10}_{-0.09}$ & $286.4/231$ \\
XP25 & $0.46^{+0.05}_{-0.05}$ & $1.75(f)$ & $0.04^{+0.02}_{-0.02}$ & $1.51^{+0.02}_{-0.01}$ & $0.10^{+0.02}_{-0.02}$ & $0.37^{+0.02}_{-0.02}$ & $1.04^{+0.51}_{-0.32}$ & $2.62^{+1.84}_{-1.45}$ & $0.80(f)$ & $0.10(f)$ & $0.07^{+0.09}_{-0.04}$ & $6.56^{+0.04}_{-0.04}$ & $0.22^{+0.04}_{-0.04}$ &
$7.92^{+1.22}_{-1.15}$ &
$1.73^{+0.01}_{-0.01}$ & $1.92^{+0.09}_{-0.08}$ & $14.08^{+0.49}_{-0.31}$ & $12.30^{+0.11}_{-0.12}$ & $8.30^{+0.29}_{-0.18}$ & $3.11^{+0.11}_{-0.07}$ & $282.2/239$ \\

\bottomrule

\end{tabular}
\end{minipage}}
\end{table*}

\begin{table*}
    
\centering  

\rotatebox{90}{%
\begin{minipage}{\textheight}
\centering
\scriptsize
\setlength{\tabcolsep}{2.1pt}
\renewcommand{\arraystretch}{1.9}

\vspace*{-0.20cm}


\begin{tabular}{cccccccccccccccccccccc}

\toprule
OBSID &
$N_{\rm H}$ &
$edgeE_1$ &
$\tau_{\max,1}$ &
$edgeE_2$ &
$\tau_{\max,2}$ &
$kT_{\rm in}$ &
$N_{\rm disc}$ &
$R_{\rm in}$ &
$lineE_1$ &
$\sigma_1$ &
$N_{\rm gauss1}$ &
$lineE_2$ &
$\sigma_2$ &
$N_{\rm gauss2}$ &
$\Gamma$ &
$N_{\rm nth}$ &
$F_{\rm T}$ &
$F_{\rm nth}$ &
$L$ &
$\lambda_{\rm Edd}$ &
$\chi^2$/dof \\
&
($10^{22}\,\mathrm{cm^{-2}}$) &
(keV) &
&
(keV) &
&
(keV) &
($10^4$) &
($r_{\rm g}$) &
(keV) &
&
&
(keV) &
 &
 ($10^{-3}$)&
&
&
 &
 &
 &
($10^{-3}$) &
\\
\midrule

XP26 & $0.41^{+0.09}_{-0.13}$ & $1.75(f)$ & $0.02^{+0.02}_{-0.02}$ & $1.52^{+0.02}_{-0.02}$ & $0.08^{+0.03}_{-0.02}$ & $0.36^{+0.04}_{-0.05}$ & $0.68^{+1.11}_{-0.44}$ & $2.12^{+2.70}_{-1.70}$ & $0.80(f)$ & $0.10^{+0.07}_{-0.11}$ & $<0.30$ & $6.55^{+0.06}_{-0.06}$ & $0.25^{+0.07}_{-0.07}$ &
$6.26^{+1.37}_{-1.25}$ &
$1.71^{+0.02}_{-0.02}$ & $1.58^{+0.12}_{-0.10}$ & $10.90^{+0.22}_{-0.12}$ & $10.08^{+0.12}_{-0.13}$ & $6.43^{+0.13}_{-0.07}$ & $2.41^{+0.05}_{-0.03}$ & $293.1/233$ \\
XP27 & $0.59^{+0.07}_{-0.07}$ & $1.75(f)$ & $0.04^{+0.01}_{-0.02}$ & $1.56^{+0.03}_{-0.03}$ & $0.06^{+0.02}_{-0.02}$ & $0.31^{+0.02}_{-0.02}$ & $2.24^{+1.02}_{-0.66}$ & $3.84^{+2.59}_{-2.09}$ & $0.80(f)$ & $0.12^{+0.03}_{-0.03}$ & $0.16^{+0.15}_{-0.12}$ & $6.66^{+0.08}_{-0.07}$ & $0.33^{+0.13}_{-0.08}$ & 
$6.85^{+1.89}_{-1.39}$ &
$1.72^{+0.02}_{-0.02}$ & $1.66^{+0.07}_{-0.07}$ & $11.88^{+0.67}_{-0.60}$ & $10.15^{+0.13}_{-0.13}$ & $7.00^{+0.39}_{-0.35}$ & $2.62^{+0.15}_{-0.13}$ & $389.4/232$ \\
XP28 & $0.52^{+0.05}_{-0.05}$ & $1.75(f)$ & $0.04^{+0.02}_{-0.02}$ & $1.52^{+0.01}_{-0.01}$ & $0.11^{+0.02}_{-0.02}$ & $0.36^{+0.02}_{-0.02}$ & $2.47^{+0.86}_{-0.62}$ & $4.04^{+2.38}_{-2.02}$ & $0.80(f)$ & $0.11^{+0.02}_{-0.02}$ & $0.23^{+0.17}_{-0.14}$ & $6.68^{+0.09}_{-0.08}$ & $0.49^{+0.17}_{-0.13}$ &
$12.30^{+3.83}_{-2.90}$ &
$1.81^{+0.02}_{-0.02}$ & $2.42^{+0.11}_{-0.10}$ & $16.48^{+0.50}_{-0.37}$ & $13.71^{+0.28}_{-0.25}$ & $9.72^{+0.29}_{-0.22}$ & $3.64^{+0.11}_{-0.08}$ & $363.4/235$ \\
XP29 & $0.42^{+0.09}_{-0.05}$ & $1.77^{+0.04}_{-0.04}$ & $0.06^{+0.03}_{-0.03}$ & $1.54^{+0.10}_{-0.06}$ & $0.11^{+0.02}_{-0.02}$ & $0.38^{+0.02}_{-0.03}$ & $1.18^{+0.87}_{-0.50}$ & $2.79^{+2.40}_{-1.81}$ & $0.80(f)$ & $0.18^{+0.17}_{-0.06}$ & $0.10^{+0.09}_{-0.08}$ & $6.64^{+0.07}_{-0.07}$ & $0.46^{+0.10}_{-0.08}$ &
$12.70^{+2.59}_{-2.18}$ &
$1.80^{+0.02}_{-0.02}$ & $2.10^{+0.14}_{-0.10}$ & $15.18^{+1.79}_{-0.66}$ & $13.19^{+0.24}_{-0.26}$ & $8.95^{+1.05}_{-0.39}$ & $3.35^{+0.39}_{-0.15}$ & $241.8/233$ \\
XP30 & $0.52^{+0.05}_{-0.05}$ & $1.75(f)$ & $0.03^{+0.02}_{-0.03}$ & $1.53^{+0.03}_{-0.03}$ & $0.09^{+0.02}_{-0.02}$ & $0.33^{+0.02}_{-0.02}$ & $3.19^{+1.51}_{-0.97}$ & $4.59^{+3.16}_{-2.53}$ & $0.80(f)$ & $0.13^{+0.04}_{-0.03}$ & $0.18^{+0.16}_{-0.14}$ & $6.62^{+0.05}_{-0.05}$ & $0.24^{+0.07}_{-0.05}$ & 
$7.83^{+1.61}_{-1.44}$ &
$1.81^{+0.02}_{-0.02}$ & $2.28^{+0.10}_{-0.09}$ & $16.31^{+0.70}_{-0.63}$ & $12.94^{+0.13}_{-0.13}$ & $9.62^{+0.41}_{-0.37}$ & $3.60^{+0.15}_{-0.14}$ & $278.8/233$ \\

XP31 & $0.52^{+0.06}_{-0.06}$ & $1.75(f)$ & $0.05^{+0.02}_{-0.02}$ & $1.51^{+0.02}_{-0.02}$ & $0.08^{+0.02}_{-0.02}$ & $0.34^{+0.02}_{-0.02}$ & $2.52^{+1.20}_{-0.77}$ & $4.08^{+2.82}_{-2.25}$ & $0.80(f)$ & $0.13^{+0.04}_{-0.03}$ & $0.20^{+0.18}_{-0.14}$ & $6.61^{+0.05}_{-0.05}$ & $0.32^{+0.08}_{-0.06}$ &
$10.20^{+2.01}_{-1.75}$ &
$1.78^{+0.02}_{-0.02}$ & $2.07^{+0.10}_{-0.09}$ & $15.34^{+0.73}_{-0.64}$ & $12.05^{+0.14}_{-0.14}$ & $9.05^{+0.43}_{-0.38}$ & $3.39^{+0.16}_{-0.14}$ & $273.0/231$ \\
XP32 & $0.44^{+0.03}_{-0.03}$ & $1.75(f)$ & $0.05^{+0.02}_{-0.02}$ & $1.49^{+0.03}_{-0.03}$ & $0.07^{+0.02}_{-0.01}$ & $0.33^{+0.02}_{-0.03}$ & $1.87^{+1.22}_{-0.64}$ & $3.51^{+2.84}_{-2.06}$ & $0.80(f)$ & $0.10(f)$ & $0.32^{+0.26}_{-0.22}$ & $6.50^{+0.12}_{-0.12}$ & $0.50(f)$ & $9.49^{+1.74}_{-1.74}$ & $1.80^{+0.01}_{-0.01}$ & $2.26^{+0.10}_{-0.10}$ & $14.78^{+0.27}_{-0.22}$ & $13.55^{+0.19}_{-0.19}$ & $8.71^{+0.16}_{-0.13}$ & $3.26^{+0.06}_{-0.05}$ & $299.3/235$ \\
XP33 & $0.47^{+0.08}_{-0.05}$ & $1.75(f)$ & $0.05^{+0.02}_{-0.02}$ & $1.49^{+0.02}_{-0.02}$ & $0.10^{+0.03}_{-0.02}$ & $0.34^{+0.03}_{-0.02}$ & $2.11^{+1.36}_{-0.76}$ & $3.73^{+2.99}_{-2.24}$ & $0.80(f)$ & $0.11^{+0.05}_{-0.06}$ & $0.16^{+0.39}_{-0.13}$ & $6.62^{+0.12}_{-0.11}$ & $0.50(f)$ & $8.85^{+1.72}_{-1.73}$ & $1.81^{+0.02}_{-0.02}$ & $2.08^{+0.11}_{-0.11}$ & $14.14^{+3.21}_{-0.47}$ & $11.88^{+0.17}_{-0.09}$ & $8.34^{+1.89}_{-0.27}$ & $3.12^{+0.71}_{-0.10}$ & $338.1/233$ \\
XP34 & $0.44^{+0.05}_{-0.04}$ & $1.78^{+0.05}_{-0.04}$ & $0.07^{+0.02}_{-0.02}$ & $1.52^{+0.02}_{-0.02}$ & $0.10^{+0.02}_{-0.02}$ & $0.37^{+0.02}_{-0.02}$ & $2.00^{+0.87}_{-0.60}$ & $3.63^{+2.40}_{-1.99}$ & $0.80(f)$ & $0.10(f)$ & $<0.20$ & $6.67^{+0.11}_{-0.12}$ & $0.76^{+0.24}_{-0.19}$ & 
$18.80^{+7.56}_{-5.02}$ &
$1.85^{+0.03}_{-0.03}$ & $2.58^{+0.15}_{-0.14}$ & $18.31^{+0.74}_{-0.53}$ & $14.42^{+0.19}_{-0.19}$ & $10.80^{+0.44}_{-0.31}$ & $4.04^{+0.16}_{-0.12}$ & $287.7/234$ \\
XP35 & $0.42^{+0.06}_{-0.04}$ & $1.75(f)$ & $0.04^{+0.04}_{-0.04}$ & $1.54^{+0.02}_{-0.03}$ & $0.05^{+0.03}_{-0.02}$ & $0.37^{+0.03}_{-0.04}$ & $1.59^{+2.37}_{-0.93}$ & $3.24^{+3.95}_{-2.47}$ & $0.80(f)$ & $0.41^{+0.05}_{-0.05}$ & $0.54^{+0.30}_{-0.46}$ & $6.68^{+0.06}_{-0.06}$ & $0.42^{+0.10}_{-0.08}$ &
$14.00^{+2.87}_{-2.41}$ &
$1.87^{+0.02}_{-0.02}$ & $2.64^{+0.22}_{-0.22}$ & $17.80^{+1.81}_{-0.58}$ & $14.41^{+0.31}_{-0.34}$ & $10.50^{+1.07}_{-0.34}$ & $3.93^{+0.40}_{-0.13}$ & $322.8/234$ \\
XP36 & $0.45^{+0.03}_{-0.02}$ & $1.76^{+0.02}_{-0.02}$ & $0.10^{+0.02}_{-0.02}$ & $1.48^{+0.01}_{-0.01}$ & $0.14^{+0.01}_{-0.01}$ & $0.37^{+0.01}_{-0.01}$ & $3.58^{+0.92}_{-0.65}$ & $4.86^{+2.47}_{-2.06}$ & $0.80(f)$ & $0.08^{+0.02}_{-0.02}$ & $0.42^{+0.22}_{-0.15}$ & $6.64^{+0.07}_{-0.07}$ & $0.50^{+0.16}_{-0.11}$ &
$18.10^{+5.08}_{-3.56}$ &
$1.97^{+0.02}_{-0.02}$ & $3.66^{+0.17}_{-0.15}$ & $24.74^{+0.69}_{-0.50}$ & $18.42^{+0.26}_{-0.25}$ & $14.59^{+0.41}_{-0.30}$ & $5.46^{+0.15}_{-0.11}$ & $353.6/235$ \\
XP37 & $0.56^{+0.03}_{-0.03}$ & $1.75^{+0.01}_{-0.01}$ & $0.11^{+0.01}_{-0.01}$ & $1.48^{+0.01}_{-0.01}$ & $0.14^{+0.01}_{-0.01}$ & $0.36^{+0.01}_{-0.01}$ & $6.99^{+1.31}_{-1.08}$ & $6.79^{+2.94}_{-2.67}$ & $0.84^{+0.03}_{-0.08}$ & $0.07^{+0.04}_{-0.02}$ & $1.02^{+1.42}_{-0.41}$ & $6.49^{+0.09}_{-0.11}$ & $0.72^{+0.21}_{-0.17}$ & 
$25.70^{+8.61}_{-6.04}$ &
$2.05^{+0.02}_{-0.02}$ & $4.67^{+0.18}_{-0.17}$ & $33.07^{+1.16}_{-0.92}$ & $21.63^{+0.29}_{-0.29}$ & $19.50^{+0.68}_{-0.55}$ & $7.30^{+0.26}_{-0.20}$ & $388.1/236$ \\
XP38 & $0.50^{+0.04}_{-0.03}$ & $1.75^{+0.01}_{-0.01}$ & $0.11^{+0.01}_{-0.01}$ & $1.51^{+0.01}_{-0.01}$ & $0.17^{+0.02}_{-0.01}$ & $0.37^{+0.01}_{-0.01}$ & $5.78^{+1.13}_{-0.84}$ & $6.17^{+2.73}_{-2.35}$ & $0.85^{+0.03}_{-0.09}$ & $0.09^{+0.05}_{-0.03}$ & $0.77^{+1.49}_{-0.36}$ & $6.55^{+0.05}_{-0.05}$ & $0.37^{+0.12}_{-0.08}$ &
$16.30^{+3.72}_{-2.71}$ &
$2.01^{+0.02}_{-0.02}$ & $3.85^{+0.15}_{-0.14}$ & $29.67^{+1.45}_{-0.91}$ & $18.78^{+0.25}_{-0.25}$ & $17.49^{+0.86}_{-0.54}$ & $6.55^{+0.32}_{-0.20}$ & $378.6/234$ \\
XP39 & $0.53^{+0.04}_{-0.02}$ & $1.74^{+0.01}_{-0.01}$ & $0.12^{+0.01}_{-0.01}$ & $1.50^{+0.01}_{-0.01}$ & $0.14^{+0.01}_{-0.01}$ & $0.37^{+0.01}_{-0.02}$ & $8.54^{+1.47}_{-1.03}$ & $7.51^{+3.11}_{-2.60}$ & $0.88^{+0.02}_{-0.07}$ & $0.06^{+0.05}_{-0.03}$ & $0.54^{+1.04}_{-0.22}$ & $6.58^{+0.05}_{-0.06}$ & $0.51^{+0.15}_{-0.10}$ & 
$26.50^{+6.47}_{-4.50}$ &
$2.10^{+0.02}_{-0.02}$ & $5.23^{+0.43}_{-0.18}$ & $36.75^{+3.08}_{-0.36}$ & $23.46^{+0.31}_{-0.30}$ & $21.67^{+1.82}_{-0.21}$ & $8.11^{+0.68}_{-0.08}$ & $341.7/238$ \\
XP40 & $0.57^{+0.05}_{-0.03}$ & $1.75^{+0.01}_{-0.01}$ & $0.10^{+0.01}_{-0.01}$ & $1.50^{+0.01}_{-0.01}$ & $0.14^{+0.02}_{-0.01}$ & $0.36^{+0.01}_{-0.01}$ & $11.50^{+2.24}_{-1.60}$ & $8.71^{+3.84}_{-3.25}$ & $0.86^{+0.03}_{-0.08}$ & $0.08^{+0.04}_{-0.03}$ & $1.14^{+1.96}_{-0.55}$ & $6.62^{+0.07}_{-0.08}$ & $0.65^{+0.14}_{-0.11}$ & 
$29.20^{+6.74}_{-5.19}$ &
$2.18^{+0.02}_{-0.02}$ & $5.84^{+0.25}_{-0.23}$ & $42.61^{+2.49}_{-1.81}$ & $24.41^{+0.40}_{-0.37}$ & $25.12^{+1.47}_{-1.07}$ & $9.41^{+0.55}_{-0.40}$ & $347.9/235$ \\

XP41 & $0.61^{+0.04}_{-0.04}$ & $1.74^{+0.01}_{-0.01}$ & $0.12^{+0.01}_{-0.01}$ & $1.50^{+0.01}_{-0.01}$ & $0.16^{+0.01}_{-0.01}$ & $0.36^{+0.01}_{-0.01}$ & $12.30^{+2.18}_{-1.83}$ & $9.01^{+3.79}_{-3.47}$ & $0.80(f)$ & $0.13^{+0.01}_{-0.01}$ & $2.97^{+1.25}_{-0.98}$ & $6.65^{+0.05}_{-0.05}$ & $0.50^{+0.10}_{-0.08}$ & 
$29.60^{+5.35}_{-4.46}$ &
$2.14^{+0.02}_{-0.02}$ & $6.64^{+0.25}_{-0.24}$ & $49.45^{+2.52}_{-2.15}$ & $28.67^{+0.42}_{-0.41}$ & $29.16^{+1.48}_{-1.27}$ & $10.92^{+0.56}_{-0.47}$ & $384.9/239$ \\
XP42 & $0.71^{+0.03}_{-0.03}$ & $1.75^{+0.01}_{-0.01}$ & $0.11^{+0.01}_{-0.01}$ & $1.50^{+0.01}_{-0.01}$ & $0.14^{+0.01}_{-0.01}$ & $0.37^{+0.01}_{-0.01}$ & $18.00^{+2.12}_{-2.03}$ & $10.90^{+3.74}_{-3.66}$ & $0.80(f)$ & $0.11^{+0.01}_{-0.01}$ & $5.87^{+1.34}_{-1.22}$ & $6.60^{+0.06}_{-0.06}$ & $0.50(f)$ & $27.10^{+2.60}_{-2.59}$ & $2.32^{+0.02}_{-0.02}$ & $8.75^{+0.27}_{-0.29}$ & $66.41^{+2.57}_{-2.44}$ & $33.38^{+0.46}_{-0.50}$ & $39.16^{+1.52}_{-1.44}$ & $14.66^{+0.57}_{-0.54}$ & $473.2/242$ \\
XP43 & $0.75^{+0.07}_{-0.05}$ & $1.74^{+0.01}_{-0.01}$ & $0.14^{+0.01}_{-0.01}$ & $1.49^{+0.01}_{-0.01}$ & $0.17^{+0.02}_{-0.02}$ & $0.35^{+0.01}_{-0.01}$ & $22.80^{+6.12}_{-3.70}$ & $12.26^{+6.35}_{-4.94}$ & $0.76^{+0.06}_{-0.11}$ & $0.14^{+0.04}_{-0.02}$ & $3.23^{+1.88}_{-1.20}$ & $6.66^{+0.06}_{-0.07}$ & $0.60^{+0.12}_{-0.09}$ & 
$28.20^{+5.76}_{-4.39}$ &
$2.31^{+0.02}_{-0.02}$ & $7.64^{+0.35}_{-0.16}$ & $65.95^{+8.43}_{-5.11}$ & $28.79^{+0.57}_{-0.53}$ & $38.89^{+4.97}_{-3.01}$ & $14.56^{+1.86}_{-1.13}$ & $367.2/239$ \\
XP44 & $0.53^{+0.04}_{-0.02}$ & $1.75^{+0.01}_{-0.01}$ & $0.13^{+0.01}_{-0.01}$ & $1.50^{+0.01}_{-0.01}$ & $0.16^{+0.01}_{-0.01}$ & $0.36^{+0.01}_{-0.01}$ & $8.75^{+1.45}_{-1.07}$ & $7.60^{+3.09}_{-2.66}$ & $0.88^{+0.02}_{-0.05}$ & $0.07^{+0.04}_{-0.02}$ & $0.69^{+0.89}_{-0.29}$ & $6.67^{+0.06}_{-0.06}$ & $0.49^{+0.14}_{-0.10}$ & 
$20.00^{+4.92}_{-3.59}$ &
$2.06^{+0.02}_{-0.02}$ & $4.55^{+0.17}_{-0.16}$ & $35.86^{+1.54}_{-1.00}$ & $21.17^{+0.29}_{-0.27}$ & $21.14^{+0.91}_{-0.59}$ & $7.92^{+0.34}_{-0.22}$ & $397.7/237$ \\
XP45 & $0.53^{+0.05}_{-0.03}$ & $1.76^{+0.02}_{-0.02}$ & $0.09^{+0.01}_{-0.01}$ & $1.52^{+0.01}_{-0.01}$ & $0.13^{+0.02}_{-0.01}$ & $0.36^{+0.01}_{-0.01}$ & $8.33^{+1.92}_{-1.26}$ & $7.41^{+3.56}_{-2.89}$ & $0.85^{+0.05}_{-0.17}$ & $0.09^{+0.08}_{-0.04}$ & $0.67^{+2.91}_{-0.38}$ & $6.62^{+0.05}_{-0.04}$ & $0.30^{+0.14}_{-0.07}$ &
$13.30^{+3.70}_{-2.24}$ &
$2.00^{+0.02}_{-0.02}$ & $4.12^{+0.16}_{-0.14}$ & $29.64^{+0.25}_{-0.23}$ & $19.93^{+0.34}_{-0.23}$ & $17.48^{+0.15}_{-0.14}$ & $6.54^{+0.06}_{-0.05}$ & $383.2/236$ \\
XP46 & $0.56^{+0.04}_{-0.04}$ & $1.75^{+0.01}_{-0.01}$ & $0.12^{+0.01}_{-0.01}$ & $1.51^{+0.01}_{-0.01}$ & $0.16^{+0.01}_{-0.01}$ & $0.37^{+0.01}_{-0.01}$ & $8.76^{+1.61}_{-1.30}$ & $7.60^{+3.26}_{-2.92}$ & $0.80(f)$ & $0.13^{+0.01}_{-0.01}$ & $2.06^{+0.96}_{-0.75}$ & $6.66^{+0.05}_{-0.05}$ & $0.43^{+0.27}_{-0.10}$ &
$20.30^{+9.76}_{-3.75}$ &
$2.09^{+0.03}_{-0.02}$ & $5.03^{+0.24}_{-0.18}$ & $38.77^{+1.96}_{-1.66}$ & $22.49^{+0.32}_{-0.27}$ & $22.86^{+1.16}_{-0.98}$ & $8.56^{+0.43}_{-0.37}$ & $374.5/240$ \\
XP47 & $0.53^{+0.04}_{-0.04}$ & $1.75^{+0.01}_{-0.01}$ & $0.12^{+0.01}_{-0.01}$ & $1.50^{+0.01}_{-0.01}$ & $0.15^{+0.02}_{-0.02}$ & $0.36^{+0.01}_{-0.01}$ & $8.31^{+1.78}_{-1.44}$ & $7.40^{+3.43}_{-3.08}$ & $0.80(f)$ & $0.12^{+0.01}_{-0.02}$ & $1.24^{+0.76}_{-0.54}$ & $6.52^{+0.13}_{-0.14}$ & $0.92^{+0.27}_{-0.30}$ &
$29.60^{+12.64}_{-10.13}$ &
$2.09^{+0.03}_{-0.03}$ & $4.27^{+0.20}_{-0.18}$ & $32.29^{+1.66}_{-1.39}$ & $19.00^{+0.28}_{-0.30}$ & $19.04^{+0.98}_{-0.82}$ & $7.13^{+0.37}_{-0.31}$ & $324.7/236$ \\
XP48 & $0.64^{+0.03}_{-0.03}$ & $1.75^{+0.01}_{-0.01}$ & $0.12^{+0.01}_{-0.01}$ & $1.49^{+0.01}_{-0.01}$ & $0.14^{+0.01}_{-0.01}$ & $0.35^{+0.01}_{-0.01}$ & $13.70^{+2.04}_{-1.76}$ & $9.51^{+3.67}_{-3.40}$ & $0.85^{+0.02}_{-0.04}$ & $0.07^{+0.02}_{-0.02}$ & $5.92^{+1.42}_{-0.62}$ & $6.43^{+0.14}_{-0.16}$ & $0.90^{+0.26}_{-0.24}$ &
$31.60^{+12.70}_{-9.18}$ &
$2.21^{+0.03}_{-0.02}$ & $5.92^{+0.23}_{-0.21}$ & $58.09^{+3.48}_{-2.47}$ & $24.00^{+0.33}_{-0.38}$ & $34.25^{+2.05}_{-1.46}$ & $12.82^{+0.77}_{-0.55}$ & $398.2/238$ \\
XP49 & $0.55^{+0.04}_{-0.03}$ & $1.74^{+0.01}_{-0.01}$ & $0.13^{+0.01}_{-0.01}$ & $1.49^{+0.01}_{-0.01}$ & $0.15^{+0.01}_{-0.01}$ & $0.36^{+0.01}_{-0.01}$ & $8.72^{+1.47}_{-1.19}$ & $7.58^{+3.12}_{-2.81}$ & $0.80(f)$ & $0.11^{+0.01}_{-0.01}$ & $1.44^{+0.66}_{-0.47}$ & $6.60^{+0.07}_{-0.08}$ & $0.56^{+0.19}_{-0.14}$ &
$19.30^{+6.26}_{-4.23}$ &
$2.06^{+0.02}_{-0.02}$ & $4.70^{+0.18}_{-0.17}$ & $36.02^{+1.50}_{-1.19}$ & $21.60^{+0.26}_{-0.25}$ & $21.24^{+0.88}_{-0.70}$ & $7.95^{+0.33}_{-0.26}$ & $314.5/239$ \\
XP50 & $0.73^{+0.08}_{-0.04}$ & $1.75^{+0.01}_{-0.01}$ & $0.14^{+0.01}_{-0.01}$ & $1.50^{+0.01}_{-0.01}$ & $0.16^{+0.02}_{-0.02}$ & $0.36^{+0.01}_{-0.01}$ & $19.00^{+4.76}_{-2.68}$ & $11.19^{+5.60}_{-4.21}$ & $0.82^{+0.05}_{-0.12}$ & $0.12^{+0.05}_{-0.03}$ & $7.30^{+1.83}_{-1.62}$ & $6.61^{+0.05}_{-0.06}$ & $0.53^{+0.12}_{-0.09}$ &
$25.10^{+5.21}_{-3.90}$ &
$2.29^{+0.02}_{-0.02}$ & $7.25^{+0.32}_{-0.27}$ & $62.50^{+7.81}_{-3.60}$ & $28.08^{+0.59}_{-0.46}$ & $36.85^{+4.60}_{-2.12}$ & $13.80^{+1.72}_{-0.80}$ & $427.7/243$ \\

XP51 & $0.71^{+0.03}_{-0.03}$ & $1.75^{+0.01}_{-0.01}$ & $0.12^{+0.01}_{-0.01}$ & $1.50^{+0.01}_{-0.01}$ & $0.15^{+0.01}_{-0.01}$ & $0.36^{+0.01}_{-0.01}$ & $20.80^{+2.37}_{-2.10}$ & $11.71^{+3.95}_{-3.72}$ & $0.80(f)$ & $0.12^{+0.01}_{-0.01}$ & $6.05^{+1.47}_{-1.26}$ & $6.61^{+0.05}_{-0.05}$ & $0.43^{+0.11}_{-0.08}$ &
$18.20^{+3.78}_{-2.89}$ &
$2.31^{+0.02}_{-0.02}$ & $6.65^{+0.23}_{-0.22}$ & $59.60^{+2.63}_{-2.39}$ & $23.28^{+0.67}_{-0.65}$ & $35.14^{+1.55}_{-1.41}$ & $13.16^{+0.58}_{-0.53}$ & $337.8/241$ \\
XP52 & $0.78^{+0.06}_{-0.05}$ & $1.74^{+0.01}_{-0.01}$ & $0.13^{+0.01}_{-0.01}$ & $1.50^{+0.01}_{-0.01}$ & $0.17^{+0.02}_{-0.01}$ & $0.36^{+0.01}_{-0.01}$ & $27.20^{+4.96}_{-3.85}$ & $13.39^{+5.72}_{-5.04}$ & $0.79^{+0.05}_{-0.07}$ & $0.13^{+0.03}_{-0.02}$ & $5.16^{+1.54}_{-1.64}$ & $6.59^{+0.05}_{-0.05}$ & $0.42^{+0.08}_{-0.07}$ &
$23.10^{+3.66}_{-3.27}$ &
$2.38^{+0.02}_{-0.02}$ & $8.84^{+0.30}_{-0.35}$ & $79.89^{+7.46}_{-5.45}$ & $32.00^{+0.62}_{-0.58}$ & $47.11^{+4.40}_{-3.22}$ & $17.64^{+1.65}_{-1.20}$ & $423.5/244$ \\
XP53 & $0.78^{+0.03}_{-0.03}$ & $1.75^{+0.01}_{-0.01}$ & $0.13^{+0.01}_{-0.01}$ & $1.50^{+0.01}_{-0.01}$ & $0.16^{+0.01}_{-0.01}$ & $0.37^{+0.01}_{-0.01}$ & $24.50^{+2.38}_{-2.34}$ & $12.71^{+3.97}_{-3.93}$ & $0.80(f)$ & $0.10(f)$ & $4.49^{+1.89}_{-1.79}$ & $6.63^{+0.05}_{-0.06}$ & $0.54^{+0.09}_{-0.07}$ & 
$26.80^{+4.34}_{-3.65}$ &
$2.43^{+0.02}_{-0.02}$ & $9.23^{+0.30}_{-0.30}$ & $80.32^{+3.20}_{-3.18}$ & $32.74^{+0.50}_{-0.51}$ & $47.36^{+1.89}_{-1.87}$ & $17.73^{+0.71}_{-0.70}$ & $408.7/245$ \\

\bottomrule

\end{tabular}\end{minipage}}
\end{table*}

\begin{table*}
    
\centering  

\rotatebox{90}{%
\begin{minipage}{\textheight}
\centering
\scriptsize
\setlength{\tabcolsep}{2pt}
\renewcommand{\arraystretch}{1.9}

\vspace*{-0.20cm}


\begin{tabular}{cccccccccccccccccccccc}

\toprule
OBSID &
$N_{\rm H}$ &
$edgeE_1$ &
$\tau_{\max,1}$ &
$edgeE_2$ &
$\tau_{\max,2}$ &
$kT_{\rm in}$ &
$N_{\rm disc}$ &
$R_{\rm in}$ &
$lineE_1$ &
$\sigma_1$ &
$N_{\rm gauss1}$ &
$lineE_2$ &
$\sigma_2$ &
$N_{\rm gauss2}$ &
$\Gamma$ &
$N_{\rm nth}$ &
$F_{\rm T}$ &
$F_{\rm nth}$ &
$L$ &
$\lambda_{\rm Edd}$ &
$\chi^2$/dof \\
&
($10^{22}\,\mathrm{cm^{-2}}$) &
(keV) &
&
(keV) &
&
(keV) &
($10^4$) &
($r_{\rm g}$) &
(keV) &
&
&
(keV) &
 &
 ($10^{-3}$)&
&
&
 &
 &
 &
($10^{-3}$) &
\\
\midrule
XP54 & $0.64^{+0.05}_{-0.03}$ & $1.75^{+0.01}_{-0.01}$ & $0.14^{+0.01}_{-0.01}$ & $1.49^{+0.01}_{-0.01}$ & $0.17^{+0.02}_{-0.01}$ & $0.35^{+0.01}_{-0.01}$ & $15.20^{+3.01}_{-1.95}$ & $10.01^{+4.46}_{-3.58}$ & $0.81^{+0.05}_{-0.12}$ & $0.11^{+0.05}_{-0.03}$ & $3.65^{+8.35}_{-1.72}$ & $6.62^{+0.09}_{-0.11}$ & $0.67^{+0.21}_{-0.13}$ & 
$22.60^{+7.85}_{-4.70}$ &
$2.17^{+0.02}_{-0.02}$ & $5.57^{+0.22}_{-0.20}$ & $45.97^{+3.60}_{-1.93}$ & $23.20^{+0.37}_{-0.33}$ & $27.11^{+2.12}_{-1.14}$ & $10.15^{+0.80}_{-0.43}$ & $338.4/239$ \\
XP55 & $0.55^{+0.06}_{-0.05}$ & $1.73^{+0.04}_{-0.05}$ & $0.06^{+0.03}_{-0.02}$ & $1.51^{+0.04}_{-0.05}$ & $0.06^{+0.03}_{-0.03}$ & $0.31^{+0.03}_{-0.03}$ & $6.25^{+4.93}_{-2.47}$ & $6.42^{+5.70}_{-4.04}$ & $0.80(f)$ & $0.08^{+0.02}_{-0.02}$ & $0.60^{+0.40}_{-0.24}$ & $6.54^{+0.17}_{-0.23}$ & $0.23^{+0.50}_{-0.35}$ &
$19.70^{+17.21}_{-8.67}$ &
$1.92^{+0.05}_{-0.04}$ & $3.06^{+0.25}_{-0.23}$ & $20.29^{+1.19}_{-0.87}$ & $15.41^{+0.22}_{-0.43}$ & $11.96^{+0.70}_{-0.51}$ & $4.48^{+0.26}_{-0.19}$ & $296.8/222$ \\
XP56 & $0.41^{+0.06}_{-0.02}$ & $1.75^{+0.05}_{-0.04}$ & $0.08^{+0.03}_{-0.03}$ & $1.51^{+0.03}_{-0.04}$ & $0.07^{+0.03}_{-0.01}$ & $0.37^{+0.04}_{-0.04}$ & $1.97^{+1.32}_{-0.43}$ & $3.60^{+2.96}_{-1.69}$ & $0.80(f)$ & $0.10(f)$ & $3.09^{+0.15}_{-0.26}$ & $6.50^{+0.30}_{-0.35}$ & $0.50^{+1.24}_{-0.58}$ & 
$10.30^{+76.98}_{-9.62}$ &
$1.81^{+0.09}_{-0.04}$ & $2.28^{+0.29}_{-0.16}$ & $16.25^{+0.83}_{-0.10}$ & $13.16^{+0.23}_{-0.22}$ & $9.58^{+0.49}_{-0.61}$ & $3.59^{+0.18}_{-0.23}$ & $316.3/221$ \\
XP57 & $0.39^{+0.07}_{-0.06}$ & $1.75(f)$ & $0.04^{+0.03}_{-0.03}$ & $1.50(f)$ & $0.08^{+0.03}_{-0.03}$ & $0.37^{+0.04}_{-0.04}$ & $1.32^{+1.20}_{-0.57}$ & $2.95^{+2.82}_{-1.94}$ & $0.80(f)$ & $0.10(f)$ & $<0.33$ & $6.66^{+0.08}_{-0.09}$ & $0.23^{+0.11}_{-0.07}$ & 
$7.00^{+2.52}_{-2.15}$ &
$1.74^{+0.03}_{-0.03}$ & $1.75^{+0.15}_{-0.15}$ & $13.42^{+0.72}_{-0.49}$ & $10.97^{+0.27}_{-0.26}$ & $7.91^{+0.42}_{-0.29}$ & $2.96^{+0.16}_{-0.11}$ & $258.3/216$ \\
XP58 & $0.41^{+0.07}_{-0.06}$ & $1.75(f)$ & $0.04^{+0.03}_{-0.04}$ & $1.55^{+0.03}_{-0.03}$ & $0.10^{+0.03}_{-0.03}$ & $0.36^{+0.03}_{-0.03}$ & $1.73^{+1.59}_{-0.73}$ & $3.38^{+3.24}_{-2.20}$ & $0.80(f)$ & $0.10(f)$ & $<0.37$ & $6.65^{+0.11}_{-0.09}$ & $0.20^{+0.13}_{-0.08}$ &
$5.22^{+2.26}_{-1.82}$ &
$1.78^{+0.03}_{-0.03}$ & $1.96^{+0.15}_{-0.14}$ & $14.35^{+0.74}_{-0.57}$ & $11.55^{+0.42}_{-0.09}$ & $8.46^{+0.43}_{-0.34}$ & $3.17^{+0.16}_{-0.13}$ & $248.9/220$ \\
XP59 & $0.70^{+0.10}_{-0.09}$ & $1.75(f)$ & $0.05^{+0.02}_{-0.01}$ & $1.50(f)$ & $0.06^{+0.04}_{-0.04}$ & $0.26^{+0.03}_{-0.02}$ & $25.40^{+12.43}_{-6.00}$ & $12.94^{+9.05}_{-6.29}$ & $0.80(f)$ & $0.10(f)$ & $0.44^{+0.49}_{-0.32}$ & $6.56^{+0.16}_{-0.17}$ & $0.50(f)$ & $19.30^{+2.76}_{-2.78}$ & $1.83^{+0.03}_{-0.03}$ & $2.33^{+0.14}_{-0.15}$ & $14.98^{+1.38}_{-1.06}$ & $12.00^{+0.37}_{-0.18}$ & $8.83^{+0.81}_{-0.62}$ & $3.31^{+0.30}_{-0.23}$ & $233.2/219$ \\
XP60 & $0.53^{+0.15}_{-0.08}$ & $1.75(f)$ & $0.04^{+0.03}_{-0.04}$ & $1.50(f)$ & $0.07^{+0.03}_{-0.04}$ & $0.31^{+0.04}_{-0.06}$ & $3.77^{+12.32}_{-2.18}$ & $4.99^{+9.01}_{-3.79}$ & $0.80(f)$ & $0.10(f)$ & $0.28^{+0.55}_{-0.25}$ & $6.74^{+0.31}_{-0.52}$ & $0.83^{+1.77}_{-0.51}$ & 
$13.50^{+12.82}_{-8.15}$ &
$1.81^{+0.20}_{-0.05}$ & $2.24^{+0.63}_{-0.22}$ & $15.27^{+1.75}_{-1.08}$ & $12.35^{+0.40}_{-0.29}$ & $9.00^{+1.03}_{-0.63}$ & $3.37^{+0.39}_{-0.24}$ & $231.0/221$ \\

XP61 & $0.50^{+0.06}_{-0.06}$ & $1.75(f)$ & $0.06^{+0.03}_{-0.03}$ & $1.51^{+0.04}_{-0.03}$ & $0.08^{+0.03}_{-0.03}$ & $0.35^{+0.03}_{-0.03}$ & $2.54^{+1.84}_{-0.97}$ & $4.09^{+3.48}_{-2.53}$ & $0.80(f)$ & $0.10(f)$ & $0.26^{+0.32}_{-0.24}$ & $6.52^{+0.11}_{-0.09}$ & $0.24^{+0.13}_{-0.08}$ & 
$8.35^{+2.84}_{-2.35}$ &
$1.81^{+0.03}_{-0.03}$ & $2.19^{+0.16}_{-0.16}$ & $16.35^{+0.91}_{-0.74}$ & $12.66^{+0.27}_{-0.28}$ & $9.64^{+0.54}_{-0.44}$ & $3.61^{+0.20}_{-0.16}$ & $317.4/220$ \\
XP62 & $0.39^{+0.07}_{-0.05}$ & $1.73^{+0.08}_{-0.07}$ & $0.06^{+0.04}_{-0.02}$ & $1.49^{+0.03}_{-0.04}$ & $0.09^{+0.05}_{-0.02}$ & $0.35^{+0.06}_{-0.04}$ & $1.69^{+2.11}_{-0.58}$ & $3.34^{+3.73}_{-1.96}$ & $0.80(f)$ & $0.10(f)$ & $0.34^{+0.21}_{-0.19}$ & $6.50^{+0.19}_{-0.23}$ & $0.92^{+0.48}_{-0.45}$ & $21.90^{+14.71}_{-10.66}$ & 
$1.85^{+0.06}_{-0.05}$ & $2.12^{+0.25}_{-0.24}$ & $13.94^{+0.93}_{-0.30}$ & $11.68^{+0.31}_{-0.42}$ & $8.22^{+0.55}_{-0.18}$ & $3.08^{+0.20}_{-0.07}$ & $249.2/217$ \\
XP63 & $0.45^{+0.13}_{-0.10}$ & $1.75(f)$ & $0.06^{+0.06}_{-0.06}$ & $1.54^{+0.04}_{-0.04}$ & $0.13^{+0.06}_{-0.06}$ & $0.38^{+0.06}_{-0.06}$ & $1.53^{+3.13}_{-0.88}$ & $3.18^{+4.54}_{-2.41}$ & $0.80(f)$ & $0.10(f)$ & $<0.93$ & $6.48^{+0.36}_{-0.33}$ & $0.50(f)$ & $12.20^{+5.90}_{-5.90}$ & $1.79^{+0.05}_{-0.06}$ & $2.06^{+0.34}_{-0.31}$ & $15.74^{+1.73}_{-1.17}$ & $12.42^{+0.58}_{-0.59}$ & $9.28^{+1.02}_{-0.69}$ & $3.47^{+0.38}_{-0.26}$ & $211.0/196$ \\
XP64 & $0.45^{+0.10}_{-0.06}$ & $1.75(f)$ & $0.06^{+0.03}_{-0.06}$ & $1.51^{+0.03}_{-0.04}$ & $0.08^{+0.03}_{-0.03}$ & $0.31^{+0.05}_{-0.04}$ & $3.32^{+5.33}_{-1.83}$ & $4.68^{+5.93}_{-3.48}$ & $0.80(f)$ & $0.10(f)$ & $0.33^{+0.14}_{-0.15}$ & $6.44^{+0.26}_{-0.36}$ & $1.07^{+0.78}_{-0.43}$ & $22.90^{+36.82}_{-10.99}$ & 
$1.85^{+0.08}_{-0.04}$ & $2.30^{+0.27}_{-0.21}$ & $14.21^{+0.86}_{-0.38}$ & $12.01^{+0.37}_{-0.62}$ & $8.38^{+0.51}_{-0.23}$ & $3.14^{+0.19}_{-0.08}$ & $245.6/218$ \\
XP65 & $0.61^{+0.07}_{-0.07}$ & $1.75(f)$ & $0.04^{+0.05}_{-0.06}$ & $1.50(f)$ & $0.09^{+0.03}_{-0.03}$ & $0.29^{+0.03}_{-0.02}$ & $8.22^{+6.42}_{-4.26}$ & $7.36^{+6.51}_{-5.30}$ & $0.80(f)$ & $0.06^{+0.02}_{-0.02}$ & $0.88^{+0.43}_{-0.36}$ & $6.41^{+0.36}_{-0.36}$ & $0.50(f)$ & $7.96^{+2.95}_{-2.95}$ & $1.84^{+0.03}_{-0.03}$ & $2.32^{+0.14}_{-0.16}$ & $16.52^{+1.06}_{-0.83}$ & $12.22^{+0.22}_{-0.22}$ & $9.74^{+0.62}_{-0.49}$ & $3.65^{+0.23}_{-0.18}$ & $234.1/218$ \\
XP66 & $0.58^{+0.10}_{-0.05}$ & $1.75(f)$ & $0.04^{+0.03}_{-0.03}$ & $1.50(f)$ & $0.05^{+0.03}_{-0.03}$ & $0.28^{+0.03}_{-0.02}$ & $8.49^{+7.54}_{-4.80}$ & $7.48^{+7.05}_{-5.62}$ & $0.80(f)$ & $0.10(f)$ & $<0.49$ & $6.47^{+0.26}_{-0.42}$ & $1.17^{+0.75}_{-0.45}$ &
$35.60^{+51.71}_{-16.45}$ &
$1.97^{+0.09}_{-0.05}$ & $2.72^{+0.27}_{-0.22}$ & $16.43^{+1.60}_{-1.22}$ & $12.33^{+0.45}_{-0.27}$ & $9.69^{+0.94}_{-0.72}$ & $3.63^{+0.35}_{-0.27}$ & $272.8/221$ \\
XP67 & $0.54^{+0.08}_{-0.06}$ & $1.75(f)$ & $0.03^{+0.03}_{-0.03}$ & $1.50(f)$ & $0.11^{+0.03}_{-0.03}$ & $0.32^{+0.03}_{-0.03}$ & $6.16^{+5.59}_{-2.61}$ & $6.37^{+6.07}_{-4.15}$ & $0.80(f)$ & $0.10(f)$ & $0.52^{+0.52}_{-0.35}$ & $6.66^{+0.11}_{-0.11}$ & $0.39^{+0.47}_{-0.12}$ & 
 $11.70^{+11.17}_{-3.40}$ & 
$1.92^{+0.05}_{-0.03}$ & $2.83^{+0.23}_{-0.20}$ & $19.15^{+1.44}_{-1.08}$ & $14.09^{+0.32}_{-0.33}$ & $11.29^{+0.85}_{-0.63}$ & $4.23^{+0.32}_{-0.24}$ & $259.6/221$ \\
XP68 & $0.42^{+0.06}_{-0.03}$ & $1.75(f)$ & $0.07^{+0.03}_{-0.03}$ & $1.50(f)$ & $0.08^{+0.03}_{-0.02}$ & $0.36^{+0.03}_{-0.03}$ & $2.34^{+1.81}_{-0.63}$ & $3.93^{+3.46}_{-2.04}$ & $0.80(f)$ & $0.10(f)$ & $0.45^{+0.22}_{-0.26}$ & $6.63^{+0.14}_{-0.14}$ & $0.50(f)$ & $13.90^{+3.03}_{-3.03}$ & $1.86^{+0.03}_{-0.03}$ & $2.30^{+0.19}_{-0.14}$ & $16.16^{+0.81}_{-0.30}$ & $12.69^{+0.27}_{-0.28}$ & $9.53^{+0.48}_{-0.18}$ & $3.57^{+0.18}_{-0.07}$ & $300.0/220$ \\
XP69 & $0.49^{+0.13}_{-0.08}$ & $1.75(f)$ & $0.04^{+0.04}_{-0.04}$ & $1.50(f)$ & $0.06^{+0.03}_{-0.04}$ & $0.29^{+0.04}_{-0.04}$ & $5.69^{+13.14}_{-3.30}$ & $6.13^{+9.31}_{-4.67}$ & $0.80(f)$ & $0.10(f)$ & $<0.63$ & $6.57^{+0.23}_{-0.24}$ & $0.97^{+0.50}_{-0.42}$ &
$25.60^{+24.03}_{-11.94}$ & 
$1.91^{+0.08}_{-0.05}$ & $2.45^{+0.34}_{-0.24}$ & $15.40^{+1.77}_{-0.94}$ & $12.13^{+0.33}_{-0.20}$ & $9.08^{+1.05}_{-0.56}$ & $3.40^{+0.39}_{-0.21}$ & $260.6/215$ \\
XP70 & $0.51^{+0.11}_{-0.08}$ & $1.75(f)$ & $0.06^{+0.04}_{-0.05}$ & $1.52^{+0.02}_{-0.02}$ & $0.08^{+0.41}_{-0.24}$ & $0.30^{+0.04}_{-0.04}$ & $4.45^{+7.29}_{-2.24}$ & $5.42^{+6.94}_{-3.84}$ & $0.80(f)$ & $0.10(f)$ & $0.25^{+0.03}_{-0.04}$ & $6.86^{+0.18}_{-0.18}$ & $0.50(f)$ & $10.80^{+2.87}_{-2.85}$ & $1.87^{+0.03}_{-0.03}$ & $2.21^{+0.21}_{-0.19}$ & $14.34^{+1.31}_{-0.96}$ & $11.65^{+0.21}_{-0.23}$ & $8.46^{+0.77}_{-0.57}$ & $3.17^{+0.29}_{-0.21}$ & $204.9/217$ \\

XP71 & $0.66^{+0.08}_{-0.10}$ & $1.75(f)$ & $0.01^{+0.04}_{-0.01}$ & $1.50(f)$ & $0.06^{+0.03}_{-0.04}$ & $0.27^{+0.03}_{-0.03}$ & $14.30^{+11.11}_{-8.08}$ & $9.71^{+8.56}_{-7.30}$ & $0.80(f)$ & $0.10(f)$ & $0.89^{+0.93}_{-0.55}$ & $6.66^{+0.17}_{-0.28}$ & $0.71^{+0.70}_{-0.22}$ & 
$17.40^{+25.56}_{-6.17}$ &
$1.93^{+0.07}_{-0.04}$ & $2.88^{+0.34}_{-0.23}$ & $19.08^{+2.03}_{-1.66}$ & $13.70^{+0.34}_{-0.33}$ & $11.25^{+1.20}_{-0.98}$ & $4.21^{+0.45}_{-0.37}$ & $207.9/219$ \\
XP72 & $0.59^{+0.10}_{-0.07}$ & $1.75(f)$ & $0.03^{+0.04}_{-0.03}$ & $1.52^{+0.03}_{-0.03}$ & $0.11^{+0.84}_{-0.48}$ & $0.31^{+0.03}_{-0.03}$ & $7.94^{+11.81}_{-3.69}$ & $7.24^{+8.83}_{-4.93}$ & $0.80(f)$ & $0.10(f)$ & $0.87^{+0.03}_{-0.03}$ & $6.58^{+0.20}_{-0.20}$ & $1.07^{+0.77}_{-0.33}$ &
$32.00^{+61.86}_{-13.17}$ &
$2.00^{+0.16}_{-0.05}$ &
$3.30^{+0.80}_{-0.31}$ & $21.43^{+2.60}_{-1.43}$ & $15.14^{+0.44}_{-0.43}$ & $12.64^{+1.53}_{-0.84}$ & $4.73^{+0.57}_{-0.31}$ & $253.7/220$ \\
XP73 & $0.39^{+0.07}_{-0.04}$ & $1.74^{+0.04}_{-0.04}$ & $0.07^{+0.02}_{-0.02}$ & $1.50(f)$ & $0.03^{+0.03}_{-0.03}$ & $0.39^{+0.06}_{-0.07}$ & $0.40^{+0.76}_{-0.18}$ & $1.63^{+2.24}_{-1.10}$ & $0.80(f)$ & $0.10(f)$ & $<0.15$ & $6.54^{+0.07}_{-0.07}$ & $0.32^{+0.12}_{-0.08}$ &
$10.90^{+2.93}_{-2.36}$ &
$1.68^{+0.02}_{-0.02}$ & $1.93^{+0.19}_{-0.17}$ & $14.16^{+0.52}_{-0.26}$ & $13.43^{+0.14}_{-0.14}$ & $8.35^{+0.31}_{-0.15}$ & $3.13^{+0.11}_{-0.06}$ & $230.9/229$ \\
XP74 & $0.44^{+0.08}_{-0.05}$ & $1.74^{+0.05}_{-0.06}$ & $0.06^{+0.02}_{-0.03}$ & $1.50(f)$ & $0.03^{+0.03}_{-0.03}$ & $0.37^{+0.06}_{-0.06}$ & $0.50^{+1.13}_{-0.29}$ & $1.82^{+2.73}_{-1.38}$ & $0.80(f)$ & $0.10(f)$ & $<0.20$ & $6.48^{+0.11}_{-0.10}$ & $0.26^{+0.30}_{-0.10}$ & 
$5.79^{+3.82}_{-1.96}$ &
$1.65^{+0.02}_{-0.02}$ & $1.81^{+0.15}_{-0.09}$ & $13.38^{+0.59}_{-0.37}$ & $12.44^{+0.20}_{-0.22}$ & $7.89^{+0.35}_{-0.22}$ & $2.95^{+0.13}_{-0.08}$ & $289.8/227$ \\
XP75 & $0.61^{+0.04}_{-0.05}$ & $1.75(f)$ & $0.05^{+0.04}_{-0.03}$ & $1.50(f)$ & $0.06^{+0.02}_{-0.01}$ & $0.37^{+0.03}_{-0.02}$ & $0.88^{+0.30}_{-0.24}$ & $2.41^{+1.40}_{-1.27}$ & $0.80(f)$ & $0.10(f)$ & $0.05^{+0.02}_{-0.02}$ & $6.66^{+0.05}_{-0.05}$ & $0.24^{+0.18}_{-0.18}$ &
$4.37^{+3.17}_{-2.81}$ &
$1.58^{+0.04}_{-0.03}$ & $1.60^{+0.13}_{-0.08}$ & $12.39^{+0.20}_{-0.16}$ & $11.63^{+0.19}_{-0.22}$ & $7.31^{+0.12}_{-0.10}$ & $2.73^{+0.04}_{-0.04}$ & $285.1/226$ \\
XP76 & $0.66^{+0.13}_{-0.14}$ & $1.75(f)$ & $0.04^{+0.03}_{-0.03}$ & $1.52^{+0.03}_{-0.03}$ & $0.11^{+0.04}_{-0.04}$ & $0.36^{+0.03}_{-0.03}$ & $1.53^{+1.42}_{-0.81}$ & $3.18^{+3.06}_{-2.31}$ & $0.80(f)$ & $0.16^{+0.02}_{-0.01}$ & $1.18^{+1.17}_{-0.75}$ & $6.57^{+0.07}_{-0.09}$ & $0.23^{+0.14}_{-0.09}$ &
$7.59^{+2.86}_{-2.12}$ &
$1.71^{+0.03}_{-0.03}$ & $1.91^{+0.13}_{-0.13}$ & $15.50^{+1.92}_{-1.54}$ & $12.17^{+0.15}_{-0.17}$ & $9.14^{+1.13}_{-0.91}$ & $3.42^{+0.42}_{-0.34}$ & $293.5/224$ \\
XP77 & $0.72^{+0.14}_{-0.14}$ & $1.74^{+0.02}_{-0.02}$ & $0.13^{+0.03}_{-0.04}$ & $1.48^{+0.02}_{-0.02}$ & $0.18^{+0.05}_{-0.04}$ & $0.37^{+0.03}_{-0.03}$ & $1.54^{+1.30}_{-0.75}$ & $3.19^{+2.93}_{-2.23}$ & $0.80(f)$ & $0.16^{+0.01}_{-0.01}$ & $1.99^{+1.64}_{-1.03}$ & $6.56^{+0.07}_{-0.07}$ & $0.23^{+0.12}_{-0.08}$ &
$6.64^{+2.24}_{-1.85}$ &
$1.73^{+0.03}_{-0.03}$ & $1.84^{+0.13}_{-0.13}$ & $16.04^{+2.44}_{-1.82}$ & $11.67^{+0.12}_{-0.13}$ & $9.46^{+1.44}_{-1.07}$ & $3.54^{+0.54}_{-0.40}$ & $225.5/223$ \\
XP78 & $0.67^{+0.17}_{-0.18}$ & $1.75^{+0.06}_{-0.06}$ & $0.07^{+0.04}_{-0.04}$ & $1.52^{+0.05}_{-0.05}$ & $0.08^{+0.05}_{-0.02}$ & $0.36^{+0.05}_{-0.04}$ & $1.29^{+1.66}_{-0.83}$ & $2.92^{+3.31}_{-2.34}$ & $0.80(f)$ & $0.17^{+0.03}_{-0.02}$ & $0.85^{+1.19}_{-0.70}$ & $6.43^{+0.09}_{-0.06}$ & $0.09^{+0.14}_{-0.09}$ & 
$2.64^{+1.41}_{-1.11}$ & 
$1.69^{+0.03}_{-0.03}$ & $1.73^{+0.13}_{-0.15}$ & $13.80^{+2.14}_{-1.58}$ & $11.15^{+0.05}_{-0.05}$ & $8.14^{+1.26}_{-0.93}$ & $3.05^{+0.47}_{-0.35}$ & $206.2/221$ \\
XP79 & $0.59^{+0.14}_{-0.11}$ & $1.75(f)$ & $0.05^{+0.03}_{-0.03}$ & $1.50(f)$ & $0.04^{+0.03}_{-0.03}$ & $0.29^{+0.07}_{-0.05}$ & $1.97^{+6.93}_{-1.57}$ & $3.60^{+6.76}_{-3.22}$ & $0.80(f)$ & $0.10(f)$ & $0.20^{+0.36}_{-0.18}$ & $6.67^{+0.16}_{-0.16}$ & $0.50(f)$ & $7.96^{+2.20}_{-2.21}$ &  $1.70^{+0.02}_{-0.02}$ & $1.80^{+0.14}_{-0.08}$ & $12.23^{+1.20}_{-0.75}$ & $11.06^{+0.12}_{-0.13}$ & $7.21^{+0.71}_{-0.44}$ & $2.70^{+0.26}_{-0.17}$ & $242.3/226$ \\
XP80 & $0.70^{+0.17}_{-0.19}$ & $1.72^{+0.05}_{-0.05}$ & $0.07^{+0.04}_{-0.04}$ & $1.45^{+0.04}_{-0.04}$ & $0.11^{+0.06}_{-0.06}$ & $0.31^{+0.04}_{-0.05}$ & $3.99^{+6.17}_{-2.59}$ & $5.13^{+6.38}_{-4.13}$ & $0.80(f)$ & $0.15^{+0.05}_{-0.04}$ & $1.02^{+1.69}_{-0.92}$ & $6.48^{+0.19}_{-0.19}$ & $0.50(f)$ & $10.50^{+2.81}_{-2.81}$ & $1.76^{+0.03}_{-0.03}$ & $2.34^{+0.16}_{-0.18}$ & $14.66^{+0.76}_{-0.44}$ & $13.61^{+0.16}_{-0.16}$ & $8.64^{+0.45}_{-0.26}$ & $3.24^{+0.17}_{-0.10}$ & $265.7/222$ \\
XP81 & $0.73^{+0.15}_{-0.16}$ & $1.75(f)$ & $0.05^{+0.04}_{-0.04}$ & $1.50^{+0.06}_{-0.05}$ & $0.08^{+0.05}_{-0.05}$ & $0.31^{+0.03}_{-0.04}$ & $4.05^{+6.78}_{-2.33}$ & $5.17^{+6.69}_{-3.92}$ & $0.80(f)$ & $0.15^{+0.02}_{-0.02}$ & $1.22^{+1.60}_{-0.91}$ & $6.57^{+0.10}_{-0.10}$ & $0.34^{+0.18}_{-0.09}$ &
$8.98^{+3.34}_{-2.42}$ &
$1.77^{+0.03}_{-0.03}$ & $2.23^{+0.17}_{-0.15}$ & $16.51^{+2.57}_{-2.00}$ & $12.62^{+0.16}_{-0.16}$ & $9.74^{+1.51}_{-1.18}$ & $3.64^{+0.57}_{-0.44}$ & $295.8/222$ \\

\bottomrule

\end{tabular}
\end{minipage}}
\end{table*}

\begin{table*}
\centering  

\rotatebox{90}{%
\begin{minipage}{\textheight}
\centering
\scriptsize
\setlength{\tabcolsep}{2.2pt}
\renewcommand{\arraystretch}{1.9}

\vspace*{-0.20cm}


\begin{tabular}{cccccccccccccccccccccc}

\toprule
OBSID &
$N_{\rm H}$ &
$edgeE_1$ &
$\tau_{\max,1}$ &
$edgeE_2$ &
$\tau_{\max,2}$ &
$kT_{\rm in}$ &
$N_{\rm disc}$ &
$R_{\rm in}$ &
$lineE_1$ &
$\sigma_1$ &
$N_{\rm gauss1}$ &
$lineE_2$ &
$\sigma_2$ &
$N_{\rm gauss2}$ &
$\Gamma$ &
$N_{\rm nth}$ &
$F_{\rm T}$ &
$F_{\rm nth}$ &
$L$ &
$\lambda_{\rm Edd}$ &
$\chi^2$/dof \\
&
($10^{22}\,\mathrm{cm^{-2}}$) &
(keV) &
&
(keV) &
&
(keV) &
($10^4$) &
($r_{\rm g}$) &
(keV) &
&
&
(keV) &
 &
 ($10^{-3}$)&
&
&
 &
 &
 &
($10^{-3}$) &
\\
\midrule

XP82 & $0.70^{+0.13}_{-0.14}$ & $1.74^{+0.10}_{-0.07}$ & $0.04^{+0.03}_{-0.02}$ & $1.52^{+0.03}_{-0.03}$ & $0.12^{+0.04}_{-0.04}$ & $0.32^{+0.03}_{-0.03}$ & $3.74^{+3.43}_{-1.90}$ & $4.97^{+4.75}_{-3.54}$ & $0.80(f)$ & $0.16^{+0.02}_{-0.01}$ & $1.27^{+1.36}_{-0.86}$ & $6.72^{+0.12}_{-0.12}$ & $0.37^{+0.14}_{-0.14}$ &
$8.24^{+2.87}_{-2.60}$ &
$1.76^{+0.03}_{-0.03}$ & $2.18^{+0.14}_{-0.14}$ & $16.81^{+2.22}_{-1.82}$ & $12.75^{+0.13}_{-0.13}$ & $9.91^{+1.31}_{-1.07}$ & $3.71^{+0.49}_{-0.40}$ & $262.9/222$ \\
XP83 & $0.72^{+0.17}_{-0.18}$ & $1.77^{+0.04}_{-0.04}$ & $0.10^{+0.05}_{-0.05}$ & $1.47^{+0.02}_{-0.02}$ & $0.16^{+0.06}_{-0.06}$ & $0.31^{+0.04}_{-0.03}$ & $4.34^{+5.30}_{-2.57}$ & $5.35^{+5.91}_{-4.12}$ & $0.80(f)$ & $0.15^{+0.01}_{-0.01}$ & $3.01^{+2.89}_{-1.73}$ & $6.43^{+0.08}_{-0.08}$ & $0.13^{+0.14}_{-0.07}$ &
$3.12^{+8.03}_{-1.31}$ &
$1.75^{+0.03}_{-0.03}$ & $1.93^{+0.14}_{-0.15}$ & $16.69^{+3.74}_{-2.70}$ & $10.93^{+0.16}_{-0.12}$ & $9.84^{+2.21}_{-1.59}$ & $3.68^{+0.83}_{-0.60}$ & $237.8/218$ \\
XP84 & $0.71^{+0.20}_{-0.21}$ & $1.73^{+0.05}_{-0.06}$ & $0.07^{+0.04}_{-0.04}$ & $1.50(f)$ & $0.06^{+0.06}_{-0.06}$ & $0.32^{+0.04}_{-0.05}$ & $3.09^{+5.83}_{-2.07}$ & $4.51^{+6.20}_{-3.70}$ & $0.80(f)$ & $0.15^{+0.02}_{-0.03}$ & $1.21^{+2.15}_{-1.05}$ & $6.73^{+0.19}_{-0.14}$ & $0.48^{+0.28}_{-0.17}$ & 
$12.30^{+6.64}_{-4.08}$ &
$1.77^{+0.05}_{-0.04}$ & $2.02^{+0.20}_{-0.19}$ & $15.23^{+3.23}_{-2.37}$ & $11.48^{+0.18}_{-0.19}$ & $8.98^{+1.91}_{-1.40}$ & $3.36^{+0.71}_{-0.52}$ & $206.0/213$ \\
XP85 & $0.45^{+0.10}_{-0.07}$ & $1.77^{+0.05}_{-0.06}$ & $0.06^{+0.03}_{-0.04}$ & $1.48^{+0.04}_{-0.04}$ & $0.08^{+0.03}_{-0.03}$ & $0.34^{+0.06}_{-0.06}$ & $0.97^{+2.90}_{-0.59}$ & $2.52^{+4.37}_{-1.98}$ & $0.80(f)$ & $0.10(f)$ & $<0.29$ & $6.28^{+0.23}_{-0.22}$ & $0.50(f)$ & $8.50^{+2.31}_{-2.30}$ & $1.74^{+0.02}_{-0.02}$ & $1.92^{+0.19}_{-0.16}$ & $13.04^{+0.82}_{-0.52}$ & $11.92^{+0.22}_{-0.18}$ & $7.69^{+0.48}_{-0.31}$ & $2.88^{+0.18}_{-0.12}$ & $245.4/225$ \\
XP86 & $0.46^{+0.06}_{-0.04}$ & $1.75(f)$ & $0.06^{+0.03}_{-0.03}$ & $1.50(f)$ & $0.06^{+0.03}_{-0.03}$ & $0.32^{+0.05}_{-0.05}$ & $1.66^{+2.92}_{-0.92}$ & $3.31^{+4.39}_{-2.47}$ & $0.80(f)$ & $0.10(f)$ & $1.42^{+1.04}_{-1.03}$ & $6.64^{+0.14}_{-0.15}$ & $0.57^{+0.26}_{-0.17}$ & 
$11.60^{+5.71}_{-3.79}$ &
$1.75^{+0.03}_{-0.03}$ & $1.90^{+0.16}_{-0.17}$ & $17.27^{+0.52}_{-0.35}$ & $12.14^{+0.14}_{-0.14}$ & $10.18^{+0.31}_{-0.21}$ & $3.81^{+0.12}_{-0.08}$ & $240.2/225$ \\
XP87 & $0.57^{+0.13}_{-0.12}$ & $1.75(f)$ & $0.03^{+0.03}_{-0.03}$ & $1.53^{+0.04}_{-0.04}$ & $0.09^{+0.14}_{-0.03}$ & $0.34^{+0.03}_{-0.03}$ & $2.38^{+2.27}_{-1.20}$ & $3.96^{+3.87}_{-2.82}$ & $0.80(f)$ & $0.10(f)$ & $0.60^{+0.93}_{-0.54}$ & $6.56^{+0.07}_{-0.07}$ & $0.24^{+0.08}_{-0.07}$ &
$7.64^{+2.04}_{-1.86}$ &
$1.77^{+0.02}_{-0.02}$ & $2.09^{+0.14}_{-0.14}$ & $15.24^{+1.82}_{-1.28}$ & $12.47^{+0.14}_{-0.15}$ & $8.99^{+1.08}_{-0.75}$ & $3.36^{+0.40}_{-0.28}$ & $245.5/224$ \\
XP88 & $0.51^{+0.13}_{-0.19}$ & $1.75(f)$ & $0.05^{+0.03}_{-0.03}$ & $1.52^{+0.03}_{-0.03}$ & $0.10^{+0.04}_{-0.04}$ & $0.36^{+0.03}_{-0.03}$ & $1.55^{+1.58}_{-0.77}$ & $3.20^{+3.23}_{-2.25}$ & $0.80(f)$ & $0.16^{+0.15}_{-0.05}$ & $<1.25$ & $6.63^{+0.09}_{-0.08}$ & $0.34^{+0.11}_{-0.09}$ & 
$9.16^{+2.62}_{-2.27}$ &
$1.75^{+0.03}_{-0.03}$ & $1.97^{+0.15}_{-0.13}$ & $13.85^{+0.57}_{-0.29}$ & $12.31^{+0.14}_{-0.14}$ & $8.17^{+0.34}_{-0.17}$ & $3.06^{+0.13}_{-0.07}$ & $270.9/224$ \\
XP89 & $0.46^{+0.08}_{-0.04}$ & $1.75(f)$ & $0.04^{+0.03}_{-0.03}$ & $1.52^{+0.12}_{-0.05}$ & $0.07^{+0.03}_{-0.02}$ & $0.34^{+0.04}_{-0.04}$ & $1.54^{+2.20}_{-0.64}$ & $3.19^{+3.81}_{-2.06}$ & $0.80(f)$ & $0.10(f)$ & $<0.18$ & $6.37^{+0.22}_{-0.27}$ & $0.97^{+0.45}_{-0.35}$ & 
$20.00^{+14.27}_{-8.15}$ &
$1.79^{+0.04}_{-0.03}$ & $2.09^{+0.17}_{-0.14}$ & $13.80^{+0.77}_{-0.22}$ & $12.36^{+0.14}_{-0.15}$ & $8.14^{+0.46}_{-0.13}$ & $3.05^{+0.17}_{-0.05}$ & $261.4/225$ \\
XP90 & $0.65^{+0.12}_{-0.12}$ & $1.75(f)$ & $0.01^{+0.03}_{-0.01}$ & $1.49^{+0.16}_{-0.09}$ & $0.04^{+0.04}_{-0.04}$ & $0.26^{+0.04}_{-0.02}$ & $7.82^{+12.10}_{-5.67}$ & $7.18^{+8.93}_{-6.11}$ & $0.80(f)$ & $0.10(f)$ & $0.45^{+0.46}_{-0.28}$ & $6.55^{+0.31}_{-0.36}$ & $0.50(f)$ & $6.65^{+2.54}_{-2.53}$ & $1.72^{+0.02}_{-0.02}$ & $2.19^{+0.13}_{-0.14}$ & $15.26^{+1.53}_{-1.20}$ & $12.83^{+0.14}_{-0.15}$ & $9.00^{+0.90}_{-0.71}$ & $3.37^{+0.34}_{-0.26}$ & $287.9/225$ \\

XP91 & $0.40^{+0.08}_{-0.07}$ & $1.75(f)$ & $0.06^{+0.03}_{-0.04}$ & $1.50(f)$ & $0.09^{+0.04}_{-0.04}$ & $0.35^{+0.06}_{-0.05}$ & $1.09^{+2.25}_{-0.63}$ & $2.68^{+3.85}_{-2.03}$ & $0.80(f)$ & $0.10(f)$ & $0.84^{+0.16}_{-0.17}$ & $6.43^{+0.16}_{-0.17}$ & $0.50(f)$ & $9.84^{+2.66}_{-2.66}$ & $1.74^{+0.02}_{-0.02}$ & $2.20^{+0.19}_{-0.19}$ & $15.07^{+0.71}_{-0.64}$ & $13.74^{+0.18}_{-0.21}$ & $8.89^{+0.42}_{-0.37}$ & $3.33^{+0.16}_{-0.14}$ & $260.7/227$ \\
XP92 & $0.47^{+0.10}_{-0.03}$ & $1.75(f)$ & $0.04^{+0.04}_{-0.04}$ & $1.50(f)$ & $0.06^{+0.04}_{-0.04}$ & $0.33^{+0.04}_{-0.05}$ & $2.10^{+5.04}_{-0.84}$ & $3.72^{+5.77}_{-2.35}$ & $0.80(f)$ & $0.10(f)$ & $0.86^{+0.15}_{-0.16}$ & $6.52^{+0.15}_{-0.15}$ & $0.50(f)$ & $12.00^{+2.79}_{-2.78}$ & $1.76^{+0.02}_{-0.02}$ & $2.56^{+0.22}_{-0.13}$ & $17.15^{+1.12}_{-0.34}$ & $15.20^{+0.26}_{-0.31}$ & $10.11^{+0.66}_{-0.20}$ & $3.79^{+0.25}_{-0.07}$ & $322.7/226$ \\
XP93 & $0.64^{+0.15}_{-0.16}$ & $1.75(f)$ & $0.14^{+0.05}_{-0.05}$ & $1.48^{+0.03}_{-0.03}$ & $0.19^{+0.06}_{-0.06}$ & $0.37^{+0.03}_{-0.03}$ & $1.90^{+1.64}_{-0.98}$ & $3.54^{+3.29}_{-2.54}$ & $0.80(f)$ & $0.16^{+0.02}_{-0.01}$ & $1.75^{+1.97}_{-1.14}$ & $6.52^{+0.18}_{-0.20}$ & $0.50(f)$ & $9.82^{+2.78}_{-2.79}$ & $1.79^{+0.03}_{-0.03}$ & $2.13^{+0.17}_{-0.17}$ & $17.48^{+2.98}_{-2.26}$ & $13.89^{+0.37}_{-0.48}$ & $10.31^{+1.76}_{-1.33}$ & $3.86^{+0.66}_{-0.50}$ & $238.6/222$ \\
XP94 & $0.37^{+0.04}_{-0.05}$ & $1.75^{+0.04}_{-0.05}$ & $0.08^{+0.05}_{-0.05}$ & $1.50(f)$ & $0.10^{+0.04}_{-0.04}$ & $0.37^{+0.10}_{-0.05}$ & $0.87^{+1.13}_{-0.58}$ & $2.40^{+2.74}_{-1.96}$ & $0.80(f)$ & $0.10(f)$ & $1.27^{+1.12}_{-1.02}$ & $6.56^{+0.18}_{-0.98}$ & $0.63^{+1.22}_{-0.23}$ &
$12.50^{+40.01}_{-4.64}$ &
$1.79^{+0.05}_{-0.03}$ & $2.08^{+0.18}_{-0.16}$ & $13.97^{+0.33}_{-0.38}$ & $12.43^{+0.25}_{-1.02}$ & $8.24^{+0.20}_{-0.22}$ & $3.08^{+0.07}_{-0.08}$ & $203.2/223$ \\
XP95 & $0.55^{+0.14}_{-0.15}$ & $1.76^{+0.04}_{-0.04}$ & $0.10^{+0.04}_{-0.04}$ & $1.50(f)$ & $0.12^{+0.06}_{-0.06}$ & $0.38^{+0.03}_{-0.03}$ & $1.75^{+1.52}_{-0.93}$ & $3.40^{+3.17}_{-2.48}$ & $0.80(f)$ & $0.17^{+0.08}_{-0.02}$ & $0.90^{+0.82}_{-0.78}$ & $6.61^{+0.12}_{-0.17}$ & $0.36^{+0.28}_{-0.13}$ &
$8.40^{+4.90}_{-2.82}$ &
$1.78^{+0.03}_{-0.03}$ & $2.24^{+0.17}_{-0.17}$ & $17.00^{+5.69}_{-0.37}$ & $14.03^{+0.28}_{-0.32}$ & $10.02^{+3.36}_{-0.22}$ & $3.75^{+1.26}_{-0.08}$ & $257.4/224$ \\
XP96 & $0.45^{+0.09}_{-0.05}$ & $1.75(f)$ & $0.08^{+0.04}_{-0.04}$ & $1.50(f)$ & $0.02^{+0.04}_{-0.02}$ & $0.32^{+0.07}_{-0.07}$ & $1.20^{+3.40}_{-0.57}$ & $2.81^{+4.74}_{-1.93}$ & $0.80(f)$ & $0.10(f)$ & $0.82^{+0.28}_{-0.24}$ & $6.39^{+0.13}_{-0.11}$ & $0.20^{+0.21}_{-0.14}$ &
$4.01^{+2.18}_{-1.84}$ &
$1.70^{+0.02}_{-0.02}$ & $1.73^{+0.17}_{-0.15}$ & $11.85^{+0.54}_{-0.31}$ & $10.86^{+0.20}_{-0.23}$ & $6.99^{+0.32}_{-0.18}$ & $2.62^{+0.12}_{-0.07}$ & $221.8/221$ \\
XP97 & $0.47^{+0.20}_{-0.17}$ & $1.75(f)$ & $0.09^{+0.04}_{-0.04}$ & $1.50(f)$ & $0.12^{+0.07}_{-0.07}$ & $0.38^{+0.07}_{-0.06}$ & $0.68^{+1.31}_{-0.53}$ & $2.11^{+2.93}_{-1.87}$ & $0.80(f)$ & $0.14^{+0.04}_{-0.14}$ & $<1.43$ & $6.47^{+0.17}_{-0.19}$ & $0.50(f)$ & $8.74^{+2.57}_{-2.59}$ & $1.74^{+0.03}_{-0.04}$ & $1.71^{+0.18}_{-0.23}$ & $12.54^{+1.98}_{-1.37}$ & $11.15^{+0.13}_{-0.11}$ & $7.39^{+1.17}_{-0.81}$ & $2.77^{+0.44}_{-0.30}$ & $250.9/220$ \\
XP98 & $0.53^{+0.15}_{-0.15}$ & $1.75^{+0.04}_{-0.04}$ & $0.12^{+0.05}_{-0.05}$ & $1.49^{+0.04}_{-0.04}$ & $0.14^{+0.06}_{-0.06}$ & $0.38^{+0.05}_{-0.04}$ & $0.99^{+1.09}_{-0.58}$ & $2.56^{+2.69}_{-1.95}$ & $0.80(f)$ & $0.17^{+0.05}_{-0.02}$ & $0.89^{+1.19}_{-0.66}$ & $6.51^{+0.10}_{-0.11}$ & $0.38^{+0.17}_{-0.11}$ &
$10.50^{+3.75}_{-2.93}$ &
$1.76^{+0.03}_{-0.03}$ & $1.89^{+0.17}_{-0.17}$ & $14.82^{+2.16}_{-1.56}$ & $11.82^{+0.33}_{-0.32}$ & $8.74^{+1.27}_{-0.92}$ & $3.27^{+0.48}_{-0.34}$ & $246.1/218$ \\
XP99 & $0.65^{+0.17}_{-0.19}$ & $1.75(f)$ & $0.08^{+0.05}_{-0.05}$ & $1.50(f)$ & $0.14^{+0.06}_{-0.06}$ & $0.36^{+0.04}_{-0.03}$ & $1.98^{+2.00}_{-1.15}$ & $3.62^{+3.63}_{-2.75}$ & $0.80(f)$ & $0.15^{+0.02}_{-0.02}$ & $1.28^{+1.72}_{-0.99}$ & $6.70^{+0.16}_{-0.14}$ & $0.40^{+0.25}_{-0.16}$ &
$8.28^{+4.24}_{-2.99}$ &
$1.76^{+0.04}_{-0.03}$ & $1.90^{+0.16}_{-0.17}$ & $15.24^{+2.80}_{-2.10}$ & $11.50^{+0.32}_{-0.31}$ & $8.99^{+1.65}_{-1.24}$ & $3.36^{+0.62}_{-0.46}$ & $264.0/219$ \\
XP100 & $0.69^{+0.18}_{-0.19}$ & $1.75(f)$ & $0.04^{+0.05}_{-0.04}$ & $1.50(f)$ & $0.07^{+0.07}_{-0.07}$ & $0.31^{+0.04}_{-0.04}$ & $4.44^{+7.42}_{-2.22}$ & $5.41^{+7.00}_{-3.83}$ & $0.80(f)$ & $0.14^{+0.03}_{-0.05}$ & $1.06^{+1.92}_{-0.90}$ & $6.63^{+0.16}_{-0.17}$ & $0.50(f)$ & $10.00^{+2.86}_{-2.85}$ & $1.78^{+0.03}_{-0.03}$ & $2.15^{+0.18}_{-0.18}$ & $15.93^{+3.19}_{-2.27}$ & $12.19^{+0.35}_{-0.32}$ & $9.39^{+1.88}_{-1.34}$ & $3.52^{+0.70}_{-0.50}$ & $284.1/219$ \\

XP101 & $0.72^{+0.15}_{-0.16}$ & $1.75(f)$ & $0.04^{+0.05}_{-0.04}$ & $1.50(f)$ & $0.11^{+0.06}_{-0.06}$ & $0.30^{+0.04}_{-0.04}$ & $5.92^{+9.60}_{-3.37}$ & $6.25^{+7.96}_{-4.72}$ & $0.80(f)$ & $0.12^{+0.02}_{-0.02}$ & $1.17^{+1.55}_{-0.83}$ & $6.70^{+0.20}_{-0.17}$ & $0.32^{+0.23}_{-0.16}$ & 
$6.61^{+3.51}_{-2.65}$ &
$1.79^{+0.03}_{-0.03}$ & $2.10^{+0.17}_{-0.17}$ & $15.46^{+2.70}_{-2.03}$ & $11.54^{+0.33}_{-0.25}$ & $9.12^{+1.59}_{-1.20}$ & $3.41^{+0.60}_{-0.45}$ & $218.5/218$ \\
XP102 & $0.74^{+0.21}_{-0.20}$ & $1.75(f)$ & $0.11^{+0.05}_{-0.05}$ & $1.50(f)$ & $0.13^{+0.07}_{-0.08}$ & $0.35^{+0.04}_{-0.04}$ & $1.65^{+2.19}_{-1.02}$ & $3.30^{+3.80}_{-2.59}$ & $0.80(f)$ & $0.18^{+0.05}_{-0.02}$ & $1.39^{+2.17}_{-1.02}$ & $6.64^{+0.18}_{-0.19}$ & $0.50(f)$ & $7.31^{+2.84}_{-2.86}$ & $1.73^{+0.03}_{-0.03}$ & $1.82^{+0.16}_{-0.16}$ & $14.64^{+3.19}_{-2.13}$ & $11.41^{+0.13}_{-0.06}$ & $8.63^{+1.88}_{-1.26}$ & $3.23^{+0.70}_{-0.47}$ & $266.0/217$ \\
XP103 & $0.44^{+0.10}_{-0.07}$ & $1.75(f)$ & $0.06^{+0.04}_{-0.04}$ & $1.50(f)$ & $0.07^{+0.04}_{-0.04}$ & $0.34^{+0.07}_{-0.06}$ & $1.38^{+3.45}_{-0.80}$ & $3.01^{+4.77}_{-2.30}$ & $0.80(f)$ & $0.10(f)$ & $1.42^{+0.41}_{-0.50}$ & $6.56^{+0.17}_{-0.21}$ & $0.83^{+0.38}_{-0.31}$ & 
$22.70^{+14.39}_{-8.80}$ &
$1.80^{+0.05}_{-0.04}$ & $2.28^{+0.28}_{-0.26}$ & $14.87^{+1.09}_{-0.62}$ & $13.08^{+0.35}_{-0.46}$ & $8.77^{+0.65}_{-0.37}$ & $3.28^{+0.24}_{-0.14}$ & $259.2/221$ \\
XP104 & $0.42^{+0.14}_{-0.08}$ & $1.75(f)$ & $0.07^{+0.04}_{-0.04}$ & $1.50(f)$ & $0.13^{+0.05}_{-0.04}$ & $0.37^{+0.05}_{-0.05}$ & $1.10^{+1.94}_{-0.61}$ & $2.69^{+3.58}_{-2.01}$ & $0.80(f)$ & $0.11^{+0.32}_{-0.11}$ & $<0.83$ & $6.59^{+0.22}_{-0.20}$ & $0.45^{+0.16}_{-0.15}$ & 
$9.82^{+5.35}_{-3.59}$ &
$1.77^{+0.03}_{-0.03}$ & $2.08^{+0.28}_{-0.17}$ & $14.58^{+0.36}_{-1.04}$ & $12.59^{+0.34}_{-0.34}$ & $8.60^{+0.22}_{-0.62}$ & $3.22^{+0.08}_{-0.23}$ & $215.4/220$ \\
XP105 & $0.49^{+0.07}_{-0.04}$ & $1.75(f)$ & $0.07^{+0.03}_{-0.04}$ & $1.50(f)$ & $0.07^{+0.04}_{-0.03}$ & $0.38^{+0.04}_{-0.05}$ & $0.68^{+0.83}_{-0.25}$ & $2.11^{+2.34}_{-1.29}$ & $0.80(f)$ & $0.10(f)$ & $<0.21$ & $6.61^{+0.07}_{-0.07}$ & $0.32^{+0.07}_{-0.06}$ & 
$12.40^{+2.73}_{-2.49}$ &
$1.76^{+0.03}_{-0.03}$ & $2.13^{+0.19}_{-0.16}$ & $14.86^{+0.69}_{-0.32}$ & $13.14^{+0.31}_{-0.29}$ & $8.76^{+0.41}_{-0.19}$ & $3.28^{+0.15}_{-0.07}$ & $230.6/224$ \\
XP106 & $0.44^{+0.12}_{-0.04}$ & $1.75(f)$ & $0.03^{+0.04}_{-0.03}$ & $1.50(f)$ & $0.04^{+0.04}_{-0.04}$ & $0.32^{+0.06}_{-0.05}$ & $1.77^{+5.20}_{-0.78}$ & $3.42^{+5.86}_{-2.27}$ & $0.80(f)$ & $0.10(f)$ & $1.25^{+0.14}_{-0.13}$ & $6.55^{+0.12}_{-0.15}$ & $0.45^{+0.90}_{-0.15}$ &
$11.70^{+28.36}_{-3.77}$ &
$1.76^{+0.08}_{-0.03}$ & $2.04^{+0.28}_{-0.14}$ & $13.72^{+1.55}_{-0.61}$ & $11.98^{+0.24}_{-0.42}$ & $8.09^{+0.91}_{-0.36}$ & $3.03^{+0.34}_{-0.14}$ & $221.5/221$ \\
XP107 & $0.79^{+0.16}_{-0.22}$ & $1.75(f)$ & $0.01^{+0.06}_{-0.01}$ & $1.50(f)$ & $0.03^{+0.06}_{-0.03}$ & $0.26^{+0.04}_{-0.02}$ & $7.39^{+51.44}_{-24.68}$ & $6.98^{+18.42}_{-12.76}$ & $0.80(f)$ & $0.10(f)$ & $0.84^{+0.77}_{-0.70}$ & $6.59^{+0.14}_{-0.13}$ & $0.39^{+0.17}_{-0.11}$ &
$8.65^{+3.46}_{-2.85}$ &
$1.74^{+0.03}_{-0.03}$ & $1.92^{+0.13}_{-0.14}$ & $13.96^{+2.54}_{-2.17}$ & $10.98^{+0.30}_{-0.21}$ & $8.23^{+1.50}_{-1.28}$ & $3.08^{+0.56}_{-0.48}$ & $229.8/215$ \\
XP108 & $0.53^{+0.09}_{-0.06}$ & $1.75(f)$ & $0.06^{+0.03}_{-0.02}$ & $1.50(f)$ & $0.04^{+0.02}_{-0.03}$ & $0.29^{+0.04}_{-0.03}$ & $3.55^{+4.79}_{-1.79}$ & $4.84^{+5.62}_{-3.43}$ & $0.80(f)$ & $0.10(f)$ & $1.47^{+0.19}_{-0.17}$ & $6.68^{+0.13}_{-0.10}$ & $0.13^{+0.29}_{-0.13}$ & 
$3.36^{+2.88}_{-1.80}$ &
$1.74^{+0.02}_{-0.02}$ & $2.12^{+0.14}_{-0.13}$ & $14.30^{+0.99}_{-0.49}$ & $12.48^{+0.20}_{-0.20}$ & $8.43^{+0.59}_{-0.29}$ & $3.16^{+0.22}_{-0.11}$ & $196.6/220$ \\
XP109 & $0.69^{+0.14}_{-0.15}$ & $1.75(f)$ & $0.14^{+0.04}_{-0.04}$ & $1.50(f)$ & $0.17^{+0.06}_{-0.06}$ & $0.38^{+0.03}_{-0.03}$ & $1.76^{+1.41}_{-0.87}$ & $3.41^{+3.05}_{-2.39}$ & $0.80(f)$ & $0.17^{+0.02}_{-0.01}$ & $2.17^{+2.03}_{-1.26}$ & $6.71^{+0.10}_{-0.09}$ & $0.24^{+0.10}_{-0.07}$ & 
$6.96^{+2.38}_{-2.12}$ &
$1.76^{+0.03}_{-0.03}$ & $2.08^{+0.16}_{-0.16}$ & $18.24^{+2.99}_{-2.31}$ & $12.92^{+0.33}_{-0.34}$ & $10.76^{+1.76}_{-1.36}$ & $4.03^{+0.66}_{-0.51}$ & $249.7/220$ \\
\bottomrule

\end{tabular}
\end{minipage}}
\end{table*}

\clearpage
\begin{table*}
    
\centering

\captionsetup{
    justification=justified,
    singlelinecheck=false
}

\caption{Spearman rank correlation test results and linear fitting 
results between the spectral parameters and total flux 
($\log F_{\rm T}$). For each sample, $r_{\rm s}$ denotes the 
Spearman rank correlation coefficient, $p$ represents the 
corresponding probability value, and $m$ and $c$ denote the 
slope and intercept of the best-fitting linear model, respectively. 
The results are presented separately for the intermediate, hard state observations, and the 
entire data sample.}

\label{tab:corr_linfit}

\scriptsize
\setlength{\tabcolsep}{4.5pt}
\renewcommand{\arraystretch}{1.6}

\begin{tabular}{lccccccccc}
\hline
\hline
& \multicolumn{3}{c}{Intermediate state}
& \multicolumn{3}{c}{Hard state}
& \multicolumn{3}{c}{Total data} \\
\cline{2-4}\cline{5-7}\cline{8-10}

Params
& $r_{s}$
& $p$
& $(m,c)$
& $r_{s}$
& $p$
& $(m,c)$
& $r_{s}$
& $p$
& $(m,c)$ \\
\hline

$N_{\rm H}$
& $0.95\pm0.03$ & $1.03\times10^{-11}$ & $(0.51,\;4.34)$
& $0.11\pm0.11$ & $3.14\times10^{-1}$ & $(0.07,\;1.09)$
& $0.23\pm0.09$ & $1.48\times10^{-2}$ & $(0.17,\;1.84)$ \\

$kT_{\rm in}$
& $-0.11\pm0.22$ & $6.18\times10^{-1}$ & $(0.01,\;0.40)$
& $0.05\pm0.11$ & $6.50\times10^{-1}$ & $(0.05,\;0.76)$
& $0.26\pm0.09$ & $6.49\times10^{-3}$ & $(0.05,\;0.72)$ \\

$R_{\rm in}$
& $0.97\pm0.01$ & $6.62\times10^{-15}$ & $(13.35,\;107.30)$
& $0.50\pm0.09$ & $1.13\times10^{-6}$ & $(4.66,\;40.68)$
& $0.69\pm0.06$ & $1.61\times10^{-16}$ & $(9.51,\;78.86)$ \\

$\Gamma$
& $0.98\pm0.01$ & $2.92\times10^{-16}$ & $(0.81,\;8.11)$
& $0.70\pm0.06$ & $8.54\times10^{-14}$ & $(0.52,\;5.81)$
& $0.84\pm0.03$ & $1.10\times10^{-30}$ & $(0.76,\;7.73)$ \\

$F_{\rm disc}/F_{\rm T}$
& $-0.95\pm0.03$ & $7.03\times10^{-12}$ & $(-0.61,\;-3.94)$
& $-0.69\pm0.06$ & $2.86\times10^{-13}$ & $(-0.51,\;-3.17)$
& $-0.83\pm0.04$ & $1.09\times10^{-28}$ & $(-0.56,\;-3.58)$ \\

\hline

\end{tabular}
\end{table*}

\section{Discussion}

We explored the spectral variation of Cyg X-1 using the XSPECT observations conducted during 2024-2025 for the first time. These observations exhibited spectral and intensity variations. Initial observations indicate that the emission is largely characterised by the Comptonising component. As the source evolves, the Comptonising component's contribution declines, while the thermal disc component's emission increases. This suggests cooling of the corona as more seed photons are injected into it during evolution, as reflected in the evolution of the power law index (see Figure \ref{multiplot nthcomp}). The source flux varied by at least a factor of 9, and the source exhibited a state transition from the hard state to an intermediate state of BHXRBs \citep{2006ARA&A..44...49R,2010LNP...794...53B} during the XSPECT observations, which is consistent with HR evolution. However, from the intermediate state, Cyg X-1 transitioned back to the hard state rather than the soft state in the available XSPECT observations, indicating a 'failed' state transition. In addition, we note that there are no XSPECT observations during the transition (from intermediate to hard) period (for 18 days), but the intensity and the estimated HR from the MAXI observations do not change significantly during that period of 18 days. 

Cyg X-1 has exhibited 'failed' state transitions in the past \citep{2000A&A...357L..17P, 2003A&A...411L.383P, 2006A&A...447..245W, 2006ApJ...643.1098S} associated with flares. In the XSPECT observations, we observed an increase in the X-ray flux (double-peaked structure) at the time of the 'failed' state transition (see bottom left panel of Figure \ref{multiplot nthcomp}). These observations further suggest that the 'failed' state transition (to the intermediate state) lasted  more than 20 days, after which the source transitions back to the hard state. In addition, we observed significant differences in the statistically significant parameter correlations between the hard and intermediate states. A recent study examined state-dependent variability in Cyg X-1 using 12 years of NuSTAR observations and identified the source in soft, intermediate, and hard states \citep{2026ApJ..1003...13D}. One of the NuSTAR observations conducted in July 2024 is identified as being in the hard spectral state, consistent with our results. Different explanations have been given to the 'failed' state transition of BHXRBs in the literature, which include the insufficient mass accretion rate \citep{, 2021MNRAS.507.5507A}, disc instability \citep{2001NewAR..45..449L, 2014ApJ...782L..18B}, magnetically arrested discs \citep{2008MNRAS.385L..88P}, and disc evaporation \citep{1994A&A...288..175M, 2003MNRAS.338..189M, 2007MNRAS.376..435M}. During the 2024 'failed' state transition, the source flux was elevated only for three weeks. In addition, the X-ray luminosity was $<0.5\%$ of the Eddington luminosity in the hard state, while in the intermediate state it increased to $\sim 0.5-1.8\%$ of the Eddington luminosity, which is below the critical luminosity (typically 1-4\% of the Eddington luminosity) estimated for the hard to soft state transition \citep{2003MNRAS.338..189M}. In addition, the Comptonised component was dominant and varied between $\sim 40\%$ and $\sim 83\%$ of the total flux during the three-week-long intermediate state. Thus, our study indicates that the source has an insufficient mass accretion rate and a dominant Comptonised component in its spectral evolution, which prevents a complete transition to soft state.

The correlation between the photon index and X-ray flux has been studied in BHXRBs \citep{2002ApJ...578..357Z, 2003MNRAS.342..355Z, 2004MNRAS.351..791Z, 2015MNRAS.447.1692Y, 2022MNRAS.517.3588J, 2023ApJ...945...65Y}. The correlation indicates changes in the underlying accretion geometry and coronal properties of the source during its evolution. The spectral evolution of Cyg X-1 revealed different $\rm F_{x}$- $\Gamma$ relationships, which are statistically significant, in the hard state and the intermediate state. During the hard state, the source exhibited a relatively steep $\rm F_{x}$- $\Gamma$ correlation, where the spectrum remains hard ($\Gamma \sim1.6-1.9$) despite the marginal increase in flux. This indicates a stable, hot Comptonising corona in which the spectral shape remains nearly unchanged despite flux variations \citep{2007A&ARv..15....1D}. In contrast, as the source entered the intermediate state, the source exhibited a steeper $\rm F_{x}$- $\Gamma$ correlation compared to the hard state, implying stronger spectral evolution with increasing flux. Such steepening is typically interpreted as enhanced coronal cooling due to an increased contribution of soft seed photons from the accretion disc, leading to a softer X-ray spectrum at higher X-ray flux. The different parameter correlations across the two states, therefore, reflect physically distinct accretion regimes — a corona-dominated hard state and a transitional intermediate state with evolving disc-corona coupling. 

The analysis revealed that the absorption column density showed a marginal positive trend with large uncertainties when the source is in the LHS, but it showed a statistically significant correlation with flux in the intermediate state, where the flare occurred. The possible origin of the $N_{H}$ increase in the intermediate state could be the disc wind/outflow during the flare or the geometry change in the inner disc.

 The accretion disc parameters varied during the spectral transition from the hard to intermediate states. The hard state is characterised by a relatively cool disc temperature with an average value of $\sim0.33$ keV; however, the temperature is constant at slightly higher values of $\sim 0.35-0.38$ keV in the intermediate state. Moreover, the source exhibited a weak positive ($r_{s} = 0.05 \pm 0.11$, $p = 0.65$) and negative ($r_{s} = -0.11 \pm 0.22$, $p = 0.62$) correlation in the hard and intermediate states, respectively. Interestingly, the estimated inner disc radius does not show truncation in the hard state; instead, the disc remains close to the innermost stable circular orbit (ISCO) in most observations. However, in the intermediate state, the inner disc radius was constrained to $R_{\rm in} \sim 1.6-17.4\,r_g$. The lack of disc truncation behaviour has been reported in Cyg X-1 \citep{2011A&A...533L...3D, 2012ApJ...757...11M, 2015ApJ...808....9P}  and other BHXRBs in the past \citep{2006ApJ...653..525M, 2007ApJ...666.1129R, 2010MNRAS.402..836R, 2010ApJ...709..358R, 2013ApJ...769...16R,  2023RAA....23a5015M}. Previous studies showed that the disc will remain close to the ISCO during the LHS, where the X-ray luminosity is as low as $\simeq 0.001$ times the Eddington luminosity \citep{2006ApJ...653..525M, 2012ApJ...757...11M,2013ApJ...769...16R, 2015ApJ...808....9P}. This is consistent with the XSPECT observations of Cyg X-1, where the hard state luminosity is in the range of $\sim 0.0019-0.0040\rm L_{\rm Edd}$.

Several theoretical models have been proposed to describe the absence of disc truncation in the LHS of BHXRBs. The theoretical framework proposed by \cite{1999ASPC..161..295B} suggests that the different black hole spectral states can be explained by the height and bulk velocity of magnetic flares above a disc, with the disc remaining at the ISCO. Alternatively, irradiation of the edge of the truncated inner disc by Comptonised photons or the thermal overlap between the cool truncated disc and the inner ADAF region can mimic the untruncated disc spectrum observed in the LHS \citep[see][]{2008MNRAS.388..753G, 2008A&A...488..441D}. A further possibility, explored by \cite{2007ApJ...671..695L} and \cite{2008ApJ...688..527T}, involves condensation of coronal material into a cool inner ring extending to the ISCO, which can produce the soft component even when the accretion disc is truncated. However, it is important to emphasise that the estimation of the inner disc radius from the spectral modelling alone is subject to significant systematic uncertainties, including the spectral resolution of the instrument, the assumed continuum and the geometry of the system \citep{2017MNRAS.472.4220B, 2023RAA....23a5015M}. Thus, a detailed reprocessed emission study using reflection models and X-ray polarisation studies can shed further light on the disc truncation in Cyg X-1.

\section*{Acknowledgments}

This publication uses data from the XSPECT onboard XPoSat mission of the Indian Space Research Organisation (ISRO), archived at the Indian Space Science Data Center (\href{https://www.issdc.gov.in/}{ISSDC}). This research has made use of data, software and/or web tools obtained from the High Energy Astrophysics Science Archive Research Center (HEASARC), a service of the Astrophysics Science Division at NASA/GSFC, and of the Smithsonian Astrophysical Observatory’s High Energy Astrophysics Division. We acknowledge the use of Grammarly
to proofread the paper. The authors thank Vivek K. Agrawal, Shyam Prakash, and Ranjeev Misra for their useful discussions on XSPECT data analysis and results. VJ acknowledges the support provided by the Department of Science and Technology (DST) under the ‘Fund for Improvement of S \& T Infrastructure (FIST)’ programme (SR/FST/PS-I/2022/208). VJ also thanks the Inter-University Centre for Astronomy and Astrophysics (IUCAA), Pune, India, for the Visiting Associateship.

\section*{Data Availability}

The data utilized in this study will be accessible through the Indian Space Science Data Centre (\href{https://www.issdc.gov.in/}{ISSDC})



\bibliographystyle{mnras}
\bibliography{example} 


\bsp	
\label{lastpage}
\end{document}